\documentclass[lettersize,journal]{IEEEtran}
\usepackage[T1]{fontenc}
\usepackage{newunicodechar}
\newunicodechar{Ł}{\L}
\usepackage{array}
\usepackage{amsmath,amsfonts,amssymb}
\usepackage{algorithm}
\usepackage{algorithmic}
\usepackage{cite}
\usepackage{url}
\usepackage{graphicx}
\usepackage{xcolor}
\usepackage{balance}

\usepackage{subfigure}
\usepackage{multirow}
\DeclareGraphicsExtensions{.pdf,.png,.jpg,.jpeg,.eps}
\makeatletter
\renewcommand{\section}{\@startsection{section}{1}{\z@}%
  {2ex plus .5ex minus .5ex}{.5ex plus .2ex}%
  {\normalfont\normalsize\centering\scshape}}
\renewcommand{\subsection}{\@startsection{subsection}{2}{\z@}%
  {2.2ex plus .5ex minus .5ex}{.5ex plus .2ex}%
  {\normalfont\normalsize\itshape}}
\makeatother
\begin{document}

\title{{System-Level Time-Domain Modeling of\\Coupled Power Amplifier--Antenna Arrays\\Under Modulated Excitation}}
\author{Bing Xue,~\IEEEmembership{Member,~IEEE}, Juha Ala-Laurinaho, Lauri Anttila,~\IEEEmembership{Member,~IEEE}, Anu Lehtovuori,\\Mikko Valkama,~\textit{Fellow,~IEEE}, and Ville Viikari,~\textit{Senior Member,~IEEE}%
\thanks{Manuscript received xxxx XX, 2026. Revised xxxx XX, 2026. This work was supported by Business Finland through RF ECO$^3$ project (5665/31/2024).}%
\thanks{B. Xue, J. Ala-Laurinaho, A. Lehtovuori, and V. Viikari are with the Department of Electronics and Nanoengineering, Aalto University, Espoo FI-00076, Finland (corresponding author: B. Xue, e-mail: bing.xue@aalto.fi).}
\thanks{L. Anttila and M. Valkama are with the Department of Electrical Engineering, Tampere University, 33100 Tampere, Finland.}
\thanks{This manuscript contains supplementary materials in the form of PDF.}}
\markboth{{System-Level Time-Domain Modeling of Coupled PA--Antenna Arrays}}%
{Xue \MakeLowercase{\textit{et al.}}: {System-Level Modeling of Coupled PA--Antenna Arrays}}
\maketitle
\begin{abstract}
This paper presents a system-level time-domain model and full-link framework for design-stage analysis of coupled power amplifier (PA)--antenna arrays under modulated excitation. The model includes PA nonlinearity and memory, bias-dependent DC power, and antenna mutual 
coupling. The directional effective isotropic radiated power (EIRP), error vector magnitude (EVM), and adjacent-channel leakage ratio (ACLR) are evaluated by using embedded-element patterns and recovered symbols. To accelerate full-link calculations, modulated load-pull data are used to train a parallel polynomial--temporal convolutional network for PA behavior and a compact network for DC power. The proposed model is benchmarked against an independently solved transistor-level transient reference under identical excitation, bias, and antenna-network conditions to quantify its predictive accuracy for design-stage analysis of coupled active arrays. {As a design example, beamforming weights and PA biases are jointly optimized to minimize electrical power under received-power, EVM, and ACLR constraints. Circuit simulations show that, relative to the conventional progressive element phasing for beam steering at the nominal PA bias, the frequency-flat design reduces total electrical power consumption, and the frequency-selective design achieves an even greater reduction.}
\end{abstract}

\vskip0.5\baselineskip
\section{Introduction}
\IEEEPARstart{M}{odern} radar and wireless systems increasingly integrate radio-frequency (RF) power amplifiers (PAs) and antennas to reduce passive components~\cite{Iupikov2021A}. Recent work has used electromagnetic--circuit co-simulation to evaluate large-signal PA gain and power-added efficiency during beam scanning~\cite{Sun2026Transmitting}. In these arrays, beamforming weights change each PA's active load through mutual coupling, so the nonlinear PA response affects the radiated signal~\cite{Kutinlahti2023Analyzing}. However, controlled coupling has improved effective isotropic radiated power (EIRP)~\cite{Kutinlahti2023Analyzing}, reduced intermodulation distortion (IMD)~\cite{Kutinlahti2024Minimizing}, widened bandwidth~\cite{Kalde2025Widening}. Related studies constrain active reflections~\cite{Chou2022Radiation}, increase reconfigurability~\cite{Kalde2025Leveraging}, demonstrate wide-angle scanning~\cite{Emadeddin2023WideScan}, and enhance directivity~\cite{Xu2026Directivity}. {Design-stage analysis of active arrays therefore calls for a coupled PA--antenna model that predicts how antenna characteristics, excitation, and PA bias affect directional radiation, signal quality, and electrical power consumption.}

With modulation, PA-port waves and the coupled active loads vary in time. X-parameter and load-pull methods characterize PA behavior across terminations~\cite{root2013x,ghannouchi2011load,Kutinlahti2023Analyzing,Kutinlahti2023Over,Kalde2025Widening,Kalde2025Leveraging}. Bias dependence has also been included in Cardiff and piecewise-linear behavioral models~\cite{Azad2022Bias,Tang2024BiasCSWPL}. Single- and two-tone PA--antenna studies reveal coupling-dependent gain, EIRP, and IMD, but do not directly establish broadband modulated-waveform behavior or receiver-domain error vector magnitude (EVM) and adjacent-channel leakage ratio (ACLR)~\cite{Kutinlahti2023Analyzing,Kutinlahti2023Over,Kalde2025Leveraging}. Wideband memory and load modulation have been modeled with dual-input complex-envelope and dynamic two-port formulations~\cite{Zargar2015A,Cai2017LoadMismatch,Gibiino2018}, including extraction from limited-tone characterization~\cite{Saabe2024RF}. Full-wave and circuit co-design has shown that PA nonlinearity makes the active scan element pattern power dependent~\cite{Vilenskiy2021CoDesign}. Hausmair et al.~\cite{Hausmair2017Prediction} developed a dynamic dual-input polynomial PA model with frequency-selective antenna feedback for wideband modulated arrays. Its reduced PA model assumes relatively small reflected waves and omits some cross-delay Volterra terms. Bias dependence is not explicit in the PA model, and its far-field expression uses embedded-element patterns without explicit frequency dependence. RF and DC models have also been used to predict power, linearity, and efficiency in coupled MIMO arrays~\cite{Barradas2017MIMOPower}, while reflection-aware modeling unifies output mismatch and mutual coupling~\cite{Dhar2018ReflectionAware}.

Neural network models for PAs and digital predistortion (DPD) include time-delay~\cite{Zhou2023MIMO,Fernandez2025Neural}, block-oriented~\cite{Jiang2022Block}, and recurrent structures~\cite{Kobal2022Digital,Li2025Behavioral}. Active element patterns account for mutual coupling in scan analysis~\cite{Pozar1994ActivePattern}. Other studies address array modeling, linearization, and coupling emulation~\cite{Fernandez2025Over,Cailleux2025Modelling,Wang2026Neural,Mengozzi2025Experimental,Fernandez2026Scalable}. Temporal convolutional networks (TCNs) represent PA memory~\cite{Ma2023TCN} and support wideband and quadrature-PA DPD~\cite{Duan2025TCNDPD,Yang2025RVRTCNN}. Parallel polynomial--neural models combine explicit nonlinear terms with learned corrections~\cite{Yu2020PolynomialAssisted,Silva2026BoxOriented}. Their reported implementations do not explicitly condition on load-reflection waves or PA bias. {Evaluating candidate array configurations requires accurate waveform prediction across biases and broadband loads, together with reliable convergence of the coupled PA--antenna solution.}

{This work fills this important gap and develops a broadband time-domain PA--antenna array model and full-link framework for design-stage analysis under modulated excitation.} An independently solved transistor-level circuit benchmarks the predicted waveforms, radiation, communication metrics, and DC power under the same excitation, bias, and antenna-network conditions. {PA-integrated arrays target high EIRP~\cite{Bagheri2023Gapwaveguide} and wideband operation~\cite{Zhao2025Heatsink}. Building on multi-antenna power control~\cite{siam2006adaptive} and single-tone PA--antenna optimization~\cite{Xue2026Power}, we use the model to optimize array excitation and PA bias under received-power, EVM, and ACLR constraints. The selected operating points are checked against the circuit reference.}

The contributions are as follows:
\begin{enumerate} 
\item {A broadband time-domain model couples nonlinear PAs with memory to the frequency-dependent antenna multiport network.} Its full-link implementation uses frequency-dependent complex embedded-element patterns and a virtual receiver to evaluate directional EIRP, received power, EVM, and ACLR.
\item A three-input PA model combines explicit self- and cross-wave polynomial memory features with a causal TCN correction in parallel. The branches jointly predict the complex output wave, improving waveform accuracy over polynomial-only and TCN-only baselines in the tested cases.
An auxiliary network predicts average DC power from input power, bias, and effective load reflection.
\item {As a design example, array excitation and PA bias are jointly optimized to minimize total electrical power subject to received-power, EVM, and ACLR constraints.} Shared operating-point control, frequency-flat beamforming, and frequency-selective beamforming are compared using the verified models, and the selected configurations are checked with the circuit reference.
\end{enumerate}

Section~\ref{sec:PA-ANTnew} establishes the {coupled PA--antenna array model}. Section~\ref{sec:frameworknew} describes its full-link implementation. Section~\ref{sec:PAmodelnew} presents the behavioral PA model and its circuit-based PA-level assessment with different load-pull training data. Section~\ref{sec:fulllinkvalidationnew} presents the common array configuration and full-link validation. Section~\ref{sec:applicationsnew} presents the power-minimization formulation and beamforming example. Section~\ref{sec:conclusionnew} concludes the paper.
\section{General PA--Antenna Array Beamforming Model}
\label{sec:PA-ANTnew}
This section presents a general time-domain model for PA--antenna array beamforming. For a given excitation and PA biases, the model calculates the coupled port waves, radiation, communication quality, and power consumption.
\subsection{Modulated Excitations for PA}
\begin{figure}[!t]
\centering
\includegraphics[width=0.70\linewidth]{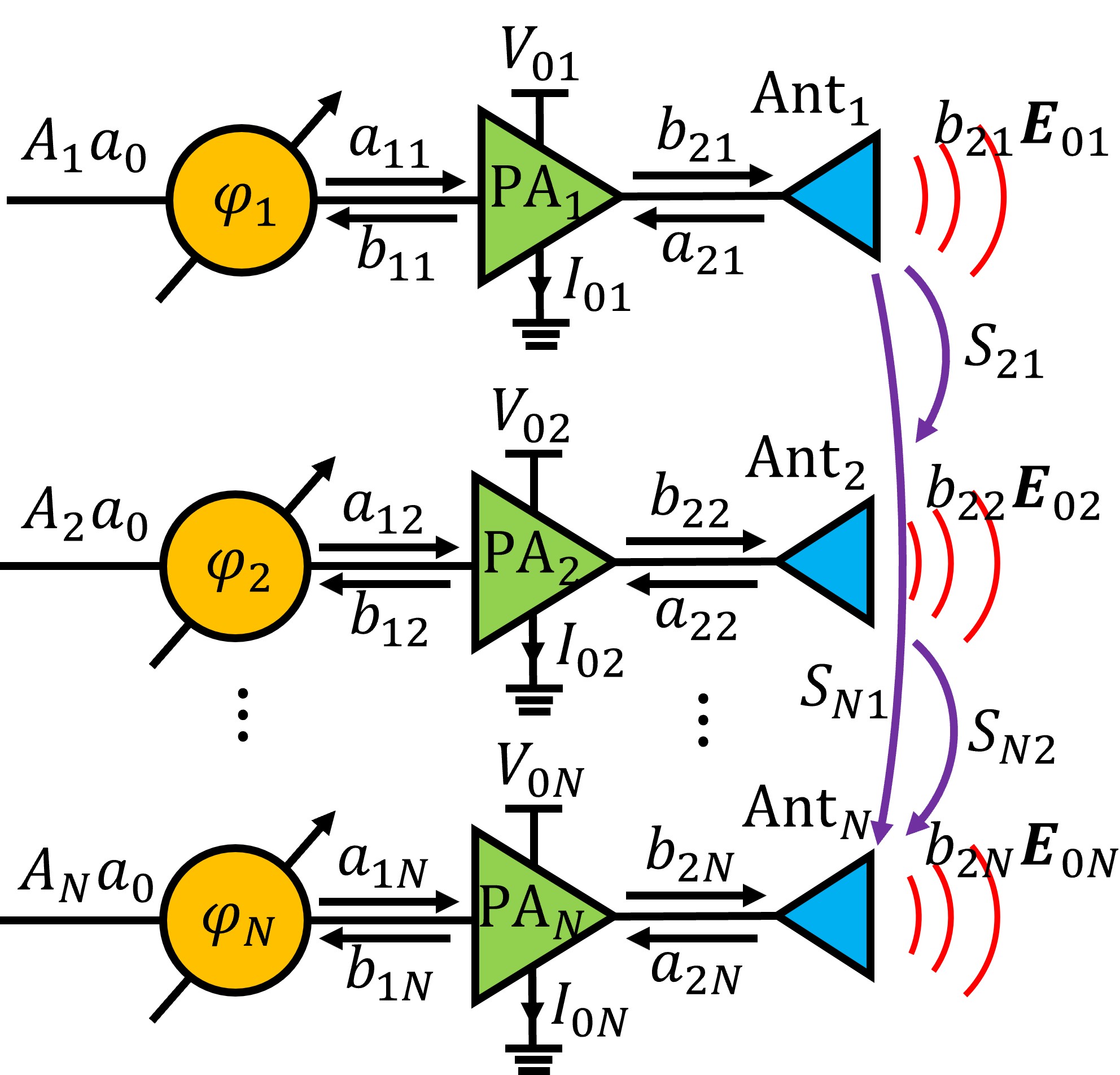}
\caption{General RF-domain PA--antenna-array model and power-wave reference planes.}
\label{fig:conceptnew}
\end{figure}

Fig.~\ref{fig:conceptnew} defines the general PA--antenna-array forward model. $N$ is the number of PA--antenna branches, $t$ is the time variable, and $f$ is frequency. $\boldsymbol{a}_1(t)$, $\boldsymbol{a}_2(t)$, and $\boldsymbol{b}_2(t)\in\mathbb{C}^{N\times1}$ denote the complex RF power waves at the PA reference planes, i.e., the incident PA input wave, the reflected wave from the load, and the PA output wave, respectively. 
The precoded symbol block $\boldsymbol{s}_1\in\mathbb{C}^{N\times U}$ is
\begin{equation}
\label{eq:newprecoder}
\boldsymbol{s}_1=\boldsymbol{A}\odot[\boldsymbol I_N\boldsymbol{s}_{0}],
\end{equation}
where $\boldsymbol{s}_0\in\mathbb{C}^{1\times U}$ is the dimensionless common symbol stream, $\boldsymbol{A}\in\mathbb{C}^{N\times U}$ is the complex excitation matrix, $\boldsymbol I_N=[1,1,\cdots,1]^{\mathsf{T}}\in\mathbb{R}^{N\times1}$, and $U$ is the number of symbol entries in one precoding block. 
The equivalent complex-baseband power waves can be represented by
\begin{equation}
\label{eq:newinputenvelope}
\tilde{\boldsymbol{a}}_1(t)=\mathcal{T}_x[\boldsymbol{s}_1].
\end{equation}
where $\mathcal{T}_x[\cdot]$ applies OFDM modulation, cyclic-prefix insertion, or other pulse shaping~\cite{molisch2010}. By up conversion, we can obtain
\begin{equation}
\label{eq:newinputwave}
\boldsymbol{a}_1(t)=\exp(j2\pi f_0t)\tilde{\boldsymbol{a}}_1(t).
\end{equation}
where $f_0$ is the carrier frequency. For frequency-flat excitation,
\begin{equation}
\label{eq:newanalogbeam}
a_{1i}(t)=A_i\exp(-j\varphi_i)a_0(t).
\end{equation}
where $A_i\geq0$ is the excitation weight magnitude, $\varphi_i$ is the phase-delay parameter, and $a_0(t)=\exp(j2\pi f_0t)\tilde a_0(t)$ is the normalized RF reference power wave with average power 1. The reference-wave normalization is
\begin{equation}
\label{eq:referencepowernew}
\frac{1}{T}\int_0^T|a_0(t)|^2\,\mathrm dt
=\frac{1}{N_{\mathrm s}}\sum_{n=1}^{N_{\mathrm s}}
|\tilde a_0[n]|^2=1.
\end{equation}
where $\tilde a_0[n]$ denotes a sampled baseband reference record of $N_{\mathrm s}$ samples. Define the frequency-flat complex-weight vector
\begin{equation}
\label{eq:flatprecoderdefinitionnew}
\begin{aligned}
\boldsymbol A_{\mathrm f}
&=[A_1e^{-j\varphi_1},\ldots,A_Ne^{-j\varphi_N}]^{\mathsf T},\\
\boldsymbol A&=\boldsymbol A_{\mathrm f}\boldsymbol I_U^{\mathsf T}.
\end{aligned}
\end{equation}
where $\boldsymbol I_U^{\mathsf T} = [1,1,\cdots,1]\in\mathbb{R}^{1\times U}$ replicates the frequency-flat weights over the $U$ symbol entries. Consequently, \eqref{eq:newprecoder}--\eqref{eq:newinputwave} reduce to \eqref{eq:newanalogbeam} for frequency-flat weights. Therefore, a fixed analog beamformer and a frequency-flat digital precoder can be expressed using the same input-wave notation. Frequency-selective precoding retains the column dependence of $\boldsymbol A$.

\subsection{General PA Behavior Model}
For an $N$-element array, when the input ports are assumed to be adequately matched to the preceding RF chains, i.e., $\boldsymbol{b}_1(t)\simeq\boldsymbol{0}\in\mathbb{C}^{N\times1}$~\cite{Kutinlahti2023Analyzing}, the PA array is represented by the three-input relation
\begin{equation}
\label{eq:newgeneralpa}
[\boldsymbol{b}_2(t),\boldsymbol{P}_{\mathrm{DC}}]
={F}_{\mathrm{PA}}(\boldsymbol{a}_1(t),\boldsymbol{a}_2(t),
\boldsymbol{V}_{0}).
\end{equation}
where $\boldsymbol{a}_q(t)=[a_{q1}(t),\ldots,a_{qN}(t)]^{\mathsf{T}}\in\mathbb{C}^{N\times1}$ for $q\in\{1,2\}$, $\boldsymbol{b}_2(t)=[b_{21}(t),\ldots,b_{2N}(t)]^{\mathsf{T}}\in\mathbb{C}^{N\times1}$, $\boldsymbol{V}_{0}=[V_{01},\ldots,V_{0N}]^{\mathsf T}\in\mathbb{R}_{+}^{N\times1}$ is the bias-voltage vector and $\boldsymbol{P}_{\mathrm{DC}}=[P_{\mathrm{DC},1},\ldots,P_{\mathrm{DC},N}]^{\mathsf T}\in\mathbb{R}_{+}^{N\times1}$ defines time-averaged DC powers. If PA circuits and their connecting lines have negligible mutual coupling, the $i^{\rm th}$ PA obeys
\begin{equation}
\label{eq:newsinglepa}
[b_{2i}(t),P_{\mathrm{DC},i}]
=f_{\mathrm{PA},i}(a_{1i}(t),a_{2i}(t),V_{0i}).
\end{equation}

Let $I_{0i}(t)\in\mathbb{R}_{+}$ be the real-valued supply current of the $i^{\rm th}$ PA. Its mean over an observation interval of duration $T\in\mathbb{R}_{+}$ is
\begin{equation}
\label{eq:newidcavg}
\bar I_{0i}=\frac{1}{T}\int_0^T I_{0i}(t)\mathrm{d}t,
\end{equation}
Thus, $\bar{\boldsymbol I}_{0}=[\bar I_{01},\ldots,\bar I_{0N}]^{\mathsf T}\in\mathbb{R}_{+}^{N\times1}$ contains the mean supply currents. Since the system-level power objective depends on these means, the current need not be resolved at every RF sample when an average DC-power observation is available. The array DC power is
\begin{equation}
\label{eq:newpdctot}
P_{\mathrm{DC,tot}}=\boldsymbol{V}_{0}^{\mathsf T}
\bar{\boldsymbol I}_{0},
\end{equation}
The root-mean-square (RMS) input-wave magnitude is
\begin{equation}
\label{eq:newmeaninputwave}
\begin{aligned}
\bar a_{1i}=\sqrt{\frac{1}{T}\int_0^T|a_{1i}(t)|^2\mathrm{d}t}.
\end{aligned}
\end{equation}
With $\bar{\boldsymbol a}_1=[\bar a_{11},\ldots,\bar a_{1N}]^{\mathsf T}\in\mathbb{R}_{+}^{N\times1}$, the input and total powers used for array-level assessment are
\begin{equation}
\label{eq:newpintot}
P_{\mathrm{in,tot}}=\|\bar{\boldsymbol a}_1\|_2^2,
\end{equation}
\begin{equation}
\label{eq:newtotalpower}
P_{\mathrm{t,tot}}=\boldsymbol{V}_{0}^{\mathsf T}
\bar{\boldsymbol I}_{0}+\|\bar{\boldsymbol a}_1\|_2^2.
\end{equation}
\subsection{Broadband Antenna-Array Network}
The frequency-dependent multiport antenna network can be represented by its S-parameter matrix $\boldsymbol{S}_{\mathrm{ant}}(f)\in\mathbb{C}^{N\times N}$. The relation between the reflected waves $\boldsymbol{a}_2(f)\in\mathbb{C}^{N\times1}$ and PA output waves $\boldsymbol{b}_2(f)\in\mathbb{C}^{N\times1}$ is 
\begin{equation}
\label{eq:newsparam}
\boldsymbol{a}_2(f)=\boldsymbol{S}_{\mathrm{ant}}(f)\boldsymbol{b}_2(f),
\end{equation}
including the port self-reflections and mutual coupling. The time and frequency domain relation is obtained through Fourier transform 
\begin{equation}
\label{eq:newb2fft}
\boldsymbol{b}_2(f)=\mathcal{F}\!\left[\boldsymbol{b}_2(t)\right],
\end{equation}
\begin{equation}
\label{eq:newa2fft}
\boldsymbol{a}_2(f)=\mathcal{F}\!\left[\boldsymbol{a}_2(t)\right].
\end{equation}
where the operator $\mathcal{F}[\cdot]$ denotes the Fourier transform. 

\subsection{Broadband Radiation Model}
Let $\theta\in[0,\pi]$, $\phi\in[0,2\pi)$, and $r$ denote the observation angles and distance. $\boldsymbol{E}_{0i}(\theta,\phi,r,f)\in\mathbb{C}^{2\times1}$ is defined as the embedded-element pattern (EEP) normalized to a unit input power wave at port $i$, with the other antenna ports terminated at the common reference impedance~\cite{Cavillot2023Embedded}. The field contribution of the array field $\boldsymbol{E}_{\mathrm{arr}}(\theta,\phi,r,f)\in\mathbb{C}^{2\times1}$ is
\begin{equation}
\label{eq:newfield}
\boldsymbol{E}_{\mathrm{arr}}(\theta,\phi,r,f)
=\boldsymbol{E}_{\mathrm{arr}}^0(\theta,\phi,r,f)\boldsymbol{b}_2(f),
\end{equation}
and its direction- and frequency-dependent EIRP is
\begin{equation}
\label{eq:neweirpf}
\operatorname{EIRP}(\theta,\phi,f)=\frac{2\pi r^2}{\eta_0}
\left\|\boldsymbol{E}_{\mathrm{arr}}(\theta,\phi,r,f)\right\|_2^2,
\end{equation}
where  $\boldsymbol{E}_{\mathrm{arr}}^0(\theta,\phi,r,f)\in\mathbb{C}^{2\times N}$. The free-space wave impedance $\eta_0\in\mathbb{R}_{+}$ and $\operatorname{EIRP}(\theta,\phi,f)\in\mathbb{R}_{+}$. According to the Parseval's theorem, the time-averaged broadband EIRP pattern is
\begin{equation}
\label{eq:newtotalEIRP}
\overline{\operatorname{EIRP}}(\theta,\phi)
=\frac{1}{T}\int_{-\infty}^{\infty}
\operatorname{EIRP}(\theta,\phi,f)\mathrm{d}f.
\end{equation}

\subsection{Directional Reception Model}
At each observation location $(\theta,\phi,r)$, a virtual receiver is characterized by a complex receive-antenna response $\boldsymbol g_{\mathrm r}(\theta,\phi,f)\in\mathbb C^{2\times1}$. The corresponding linear receive gain is
\begin{equation}
\label{eq:newrxgain}
G_{\mathrm r}(\theta,\phi,f)
=\|\boldsymbol g_{\mathrm r}(\theta,\phi,f)\|_2^2.
\end{equation}
The noise-free received power-wave spectrum is
\begin{equation}
\label{eq:newrxspectrum}
z^{0}(f)=
\frac{\lambda_0(f)}{\sqrt{4\pi\eta_0}}\,
\boldsymbol g_{\mathrm r}^{\mathsf H}(\theta,\phi,f)
\boldsymbol E_{\mathrm{arr}}(\theta,\phi,r,f),
\end{equation}
where $\lambda_0(f)$ is the free-space wavelength. The received waveform, including additive receiver noise, is
\begin{equation}
\label{eq:newrxcombine}
z(t)=\mathcal F^{-1}[z^{0}(f)]+n_{\mathrm r}(t),
\end{equation}
where $n_{\mathrm r}(t)\in\mathbb C$ is the complex receiver noise. The time-averaged received signal power excluding the noise is 
\begin{equation}
\label{eq:newtotalpr}
P_{\mathrm{r,tot}}(\theta,\phi,r)
=\frac{1}{2T}\int_{-\infty}^{\infty}|z^{(0)}(f)|^2\,\mathrm df.
\end{equation}
The receiver operator $\mathcal{R}_x[\cdot]$ maps $z(t)$ to the equalized data-symbol matrix:
\begin{equation}
\label{eq:newrxoperator}
\tilde{\boldsymbol X}=\mathcal R_x[z(t)].
\end{equation}
where $\tilde{\boldsymbol X}\in\mathbb C^{K_{\mathrm d}\times L}$. The quantities $K_{\mathrm d},L\in\mathbb N$ are the numbers of data subcarriers and orthogonal frequency-division multiplexing (OFDM) symbols. The operator performs baseband conversion, cyclic-prefix removal, FFT demodulation, channel estimation and equalization, phase correction, and data-symbol extraction~\cite{molisch2010}. Its processing chain is summarized in Section~\ref{sec:receiverprocessingnew}, with implementation details in Section S-I of the supplementary material. With the transmitted data-symbol matrix $\boldsymbol{X}\in\mathbb{C}^{K_{\mathrm d}\times L}$, the location-dependent EVM is
\begin{equation}
\label{eq:newevm}
\operatorname{EVM}(\theta,\phi,r)=
\sqrt{\frac{\|\tilde{\boldsymbol{X}}-\boldsymbol{X}\|_{\mathrm F}^2}
{\|\boldsymbol{X}\|_{\mathrm F}^2}}.
\end{equation}
ACLR is evaluated from $z(t)$ before equalization, including receiver noise when present. For a frequency band $\mathcal{B}\subset\mathbb{R}$, the received waveform's band power is
\begin{equation}
\label{eq:newbandpower}
P_{\mathcal{B}}=\int_{f\in\mathcal{B}}\widehat{S}_z(f)\mathrm{d}f,
\end{equation}
where $\widehat{S}_z(f)\in\mathbb{R}_{+}$ is the estimated power spectral density (PSD) of $z(t)$. The resulting location-dependent ACLR is
\begin{equation}
\label{eq:newaclr}
\operatorname{ACLR}(\theta,\phi,r)=\frac{P_{\mathrm{main}}}
{\max(P_{\mathrm{lower}},P_{\mathrm{upper}})},
\end{equation}
where $P_{\mathcal B}$, $P_{\mathrm{main}}$, $P_{\mathrm{lower}}$, and $P_{\mathrm{upper}}\in\mathbb{R}_{+}$ are obtained from \eqref{eq:newbandpower} over the target and adjacent channels. 

\subsection{PA--Antenna Forward Solution}
The PA and antenna form a nonlinear feedback system. For a PA realization evaluated from prescribed incident and reflected waves, Algorithm~\ref{alg:newforward} summarizes an iterative fixed-point solution of this coupled system.
\begin{algorithm}[!t]
\caption{Broadband PA--antenna forward solution}
\label{alg:newforward}
\begin{algorithmic}[1]
\STATE Set $\boldsymbol{a}_1(t)\in\mathbb{C}^{N\times1}$, $\boldsymbol{V}_{0}\in\mathbb{R}_{+}^{N\times1}$, tolerances $\epsilon_{\mathrm{abs}},\epsilon_{\mathrm{rel}}>0$, maximum iterations $K_{\max}\in\mathbb{N}$, and relaxation $\rho\in(0,1]$.
\STATE Initialize $\boldsymbol{a}_2^{(0)}(t)=\boldsymbol{0}$. Let $\beta>0$ be a numerical denominator floor.
\FOR{$k=0,\ldots,K_{\max}-1$}
\STATE Evaluate $[\boldsymbol{b}_2^{(k)},\boldsymbol{P}_{\mathrm{DC}}^{(k)}]={F}_{\mathrm{PA}}(\boldsymbol{a}_1,\boldsymbol{a}_2^{(k)},\boldsymbol{V}_{0})$.
\STATE $\hat{\boldsymbol{a}}_2^{(k)}=\mathcal{F}^{-1}\{\boldsymbol{S}_{\mathrm{ant}}\mathcal{F}[\boldsymbol{b}_2^{(k)}]\}$.
\STATE $\boldsymbol r^{(k)}=\hat{\boldsymbol a}_2^{(k)}-\boldsymbol a_2^{(k)}$.
\STATE $e_{\mathrm{abs}}^{(k)}=\max_{i,n}|r_i^{(k)}[n]|$.
\STATE $e_{\mathrm{rel}}^{(k)}=\|\boldsymbol r^{(k)}\|_{\mathrm F}/\max(\|\hat{\boldsymbol a}_2^{(k)}\|_{\mathrm F},\beta)$.
\IF{$e_{\mathrm{abs}}^{(k)}\leq\epsilon_{\mathrm{abs}}$ and $e_{\mathrm{rel}}^{(k)}<\epsilon_{\mathrm{rel}}$}
\STATE \textbf{break}.
\ENDIF
\STATE $\boldsymbol a_2^{(k+1)}=\boldsymbol a_2^{(k)}+\rho\boldsymbol r^{(k)}$.
\ENDFOR
\STATE Return PA waves, DC power, iteration count, and convergence status.
\end{algorithmic}
\end{algorithm}
\begin{figure*}[!t]
\centering
\includegraphics[width=\linewidth]{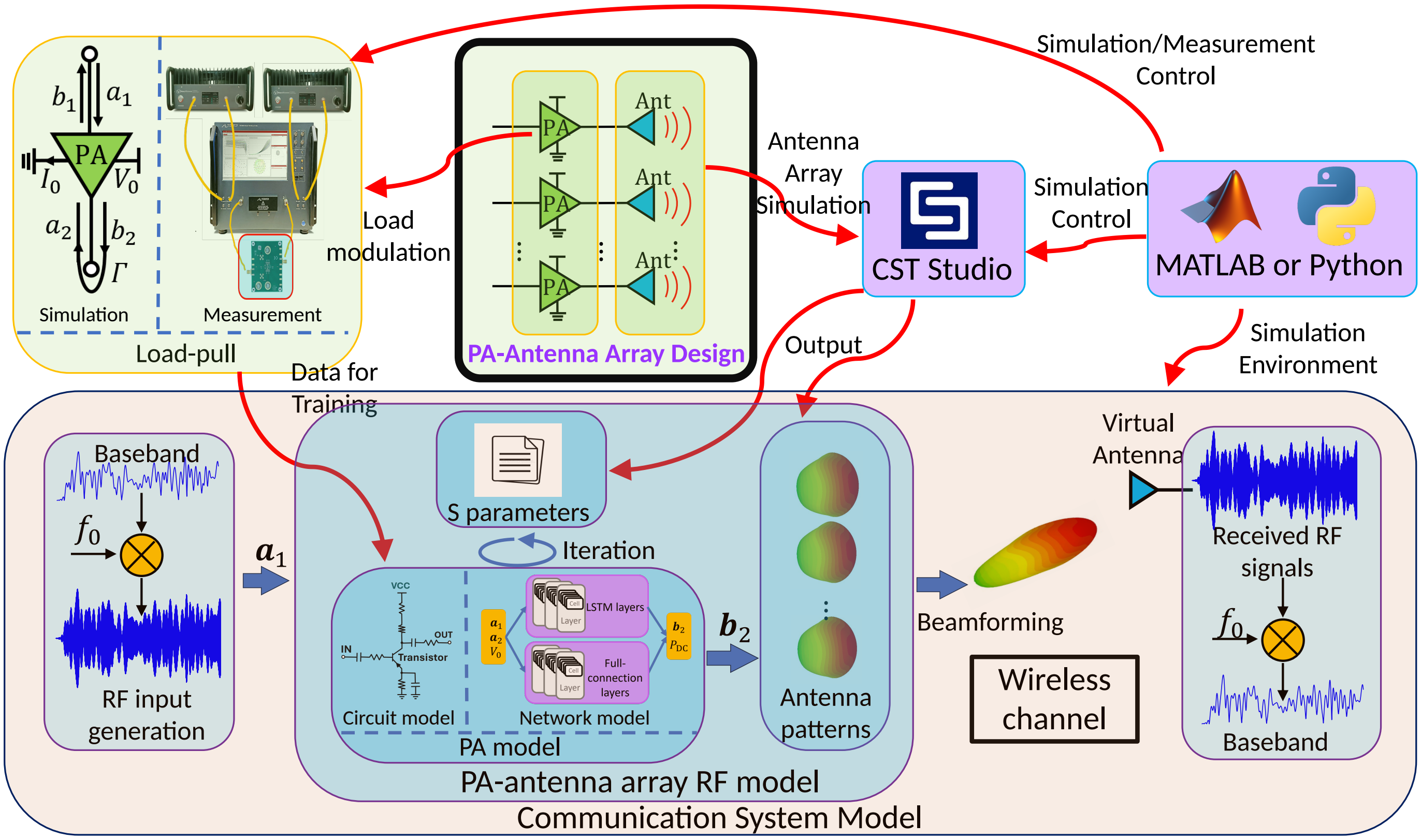}
\caption{Full-link simulation framework for evaluating PA--antenna-array beamforming in terms of directional radiation, receiver-domain signal quality, and total electrical power.}
\label{fig:systemnew}
\end{figure*}
\section{ Full-Link Simulation Framework}
\label{sec:frameworknew}
Fig.~\ref{fig:systemnew} summarizes the full-link framework for evaluating beamforming with a given excitation matrix and PA biases. The generic PA interface in \eqref{eq:newgeneralpa} can be realized by a physics-based circuit model or by a behavioral PA model identified from simulated or measured modulated load-pull data. Antenna characterization supplies the frequency-dependent multiport S-parameters and complex EEPs, which can also be obtained from simulation or measurement. \textsc{MATLAB} or \textsc{Python} scripts coordinate component characterization, waveform preparation, data exchange, and full-link evaluations.

The input waves $\boldsymbol a_1$ and bias voltages $\boldsymbol V_0$ drive the PA model. In the behavioral realization, the antenna network maps the PA output waves $\boldsymbol b_2$ to the reflected waves $\boldsymbol a_2$, and Algorithm~\ref{alg:newforward} solves the resulting feedback system. In the circuit-level realization, the transistor and dynamic antenna states are solved together in one transient calculation. The output waves are combined with the EEPs to obtain the radiated field and directional EIRP. A virtual receiver at $(\theta,\phi,r)$ evaluates received power, EVM, and ACLR, while the PA model also supplies average DC power. The same antenna and receiver description is used for the circuit and behavioral calculations.


\subsection{Transmitter and Propagation Processing}
The transmitter starts from known complex-baseband data and pilot symbols. For OFDM, an inverse FFT and cyclic-prefix insertion form the sampled waveform. Precoding or beamforming and input-power scaling produce the branch envelopes $\tilde{\boldsymbol{a}}_1$ in \eqref{eq:newprecoder}--\eqref{eq:newinputenvelope}. The corresponding complex RF power waves follow \eqref{eq:newinputwave}. The transmitted symbol grid serves as the receiver reference.

The PA--antenna solution gives the two-polarization radiated field at each observation location. We assume unobstructed line-of-sight propagation in free space: the field in \eqref{eq:newfield} includes distance-dependent spreading, and no additional multipath, blockage, or fading channel is applied. A geometry-/statistically based propagation model could instead be placed between the radiated field and receiver~\cite{molisch2010}. Such channels are outside the scope of this study.

\subsection{Receiver-Domain Processing}
\label{sec:receiverprocessingnew}
The complex receive-antenna response $\boldsymbol g_{\mathrm r}$ can be obtained from full-wave simulation of the receiving antenna. For simplicity, this study assumes unit receive gain, $G_{\mathrm r}(\theta,\phi,f)=1$, and a frequency-independent polarization response over the analyzed band:
\begin{equation}
\label{eq:newrxpolarization}
\begin{aligned}
\boldsymbol g_{\mathrm r}(\theta,\phi,f)
=\boldsymbol p(\theta,\phi,r).
\end{aligned}
\end{equation}
where the Jones vector $\|\boldsymbol p(\theta,\phi,r)\|_2=1$ specifies the receive polarization~\cite{balanis2016antenna}. Its inner product with the incident field accounts for polarization mismatch. 

The virtual receiver demodulates the received complex-baseband waveform using the known OFDM symbol boundaries, cyclic-prefix removal, and an FFT. Known-grid least-squares channel estimation, one-tap equalization, and pilot-based common-phase correction recover the data symbols used for EVM in \eqref{eq:newevm}. ACLR is evaluated directly from the time waveform $z(t)$ using a Welch power spectral density estimate~\cite{Welch1967Spectrum} and the band-power definitions in \eqref{eq:newbandpower}--\eqref{eq:newaclr}. Receiver implementation details and formulas are given in Section S-I of the supplementary material.

\section{PA-Model Construction and Validation}
\label{sec:PAmodelnew}
This section presents the behavioral PA model in~\eqref{eq:newsinglepa} using neural networks to accelerate the full-link beamforming calculations. The transistor BFP650 circuit-based load-pull data, model training, and PA-level validation are then described. Input-power, bias, and load dependence are included so that PA operating points can be varied in the subsequent array studies.

\subsection{Neural-Network-Based Behavioral PA Model}
\label{sec:behavioralpanew}
\subsubsection{Physics-Guided Parallel Polynomial--TCN Model}
For each PA branch $i$, a polynomial--TCN network (PCN) realizes the output wave part of \eqref{eq:newsinglepa}. A separate network predicts average DC power. The waveform model jointly processes the incident and reflected complex baseband waves and bias. Explicit self- and cross-wave polynomial terms express their nonlinear interactions, and a linear combination of the feature histories forms the polynomial path~\cite{Hausmair2017Prediction}. A parallel causal TCN processes the same feature history and supplies a correction in the output-magnitude preactivation and relative-phase coordinates before complex-wave reconstruction. This follows the rationale of polynomial-assisted PA modeling: explicit basis functions reduce the fitting burden on the neural path, which captures dependence beyond the finite expansion~\cite{Yu2020PolynomialAssisted}.

The input vector of the PCN network is
\begin{equation}
\label{eq:tcnrawinput}
\boldsymbol u_i[n]=
\begin{bmatrix}
\operatorname{Re}\{\tilde a_{1i}[n]\}\\
\operatorname{Im}\{\tilde a_{1i}[n]\}\\
\operatorname{Re}\{\tilde a_{2i}[n]\}\\
\operatorname{Im}\{\tilde a_{2i}[n]\}\\
V_{0i}[n]
\end{bmatrix}\in\mathbb R^{5\times1},
\end{equation}
where $n\in\mathbb Z$ is the baseband sample index, and $L_{\mathrm m}\in\mathbb N$ is the causal memory length. The causal input window is $\boldsymbol X_i[n]=[\boldsymbol u_i[n-L_{\mathrm m}+1],\ldots,\boldsymbol u_i[n]]\in\mathbb R^{5\times L_{\mathrm m}}$. The model returns 
\begin{equation}
\label{eq:tcnrawoutput}
\boldsymbol y_i[n]=[g_i[n],\Delta\varphi_i[n]]^{\mathsf T}
\end{equation}
for the current sample, where $g_i$ is the magnitude preactivation and $\Delta\varphi_i$ is the phase shift relative to $\tilde a_{1i}[n]$.

Before polynomial expansion, the physical power waves are magnitude-limited without changing their phases: $z_{ki}[m]=\operatorname{clip}_{A_{\max}}\!\left(\tilde a_{ki}[m]\right)\in\mathbb{C}$, $k\in\{1,2\}$, where $\operatorname{clip}_{A_{\max}}(z)=z\min\{1,A_{\max}/|z|\}$ for $z\ne0$ (and zero otherwise). Here $A_{\max}>0$ limits the magnitude used in the polynomial terms, rather than imposing a transmitter design constraint. High-order polynomial PA models can exhibit numerical instability~\cite{Raich2004Orthogonal}. The magnitude bound is used here to suppress excessive feature growth and improve numerical stability during training and PA--antenna iterations using Algorithm~\ref{alg:newforward}. The instantaneous self- and cross-wave terms are 
\begin{equation}
\label{eq:tcnhighercross}
\boldsymbol q_i[m]=
\begin{bmatrix}
\big[z_{1i}[m]|z_{1i}[m]|^{p-1}\big]_{p\in\mathcal P}\\
\big[z_{2i}[m]|z_{2i}[m]|^{p-1}\big]_{p\in\mathcal P}\\
\big[z_{2i}[m]|z_{1i}[m]|^{p-1}\big]_{p\in\mathcal P,\,p\ge3}\\
\big[z_{1i}^{2}[m]z_{2i}^{*}[m]|z_{1i}[m]|^{p-3}\big]_{p\in\mathcal P,\,p\ge3}\\
z_{1i}[m]|z_{2i}[m]|^2\\
z_{2i}^{2}[m]z_{1i}^{*}[m]
\end{bmatrix},
\end{equation}
where $\mathcal P$ is the selected set of odd polynomial orders. 
Delayed cross terms are
\begin{equation}
\label{eq:tcndelayedcross}
\boldsymbol q_{\delta,i}[m]=
\begin{bmatrix}
z_{1i}[m]|z_{2i}[m-\delta]|^2\\
z_{2i}[m]|z_{1i}[m-\delta]|^2\\
z_{1i}^2[m]z_{2i}^{*}[m-\delta]\\
z_{2i}^2[m]z_{1i}^{*}[m-\delta]
\end{bmatrix},\quad\delta\in\mathcal D,
\end{equation}
where $\mathcal D$ is the selected set of cross delays. The first two entries express delayed magnitude interactions and the last two express delayed phase interactions. The positive delays satisfy $\delta<L_{\mathrm{poly}}\le L_{\mathrm m}$, where $L_{\mathrm{poly}}$ is the polynomial memory length. Unavailable delayed samples at the beginning of each prediction window are zero-filled. With the operator $\mathcal Q$ interleaving the real and imaginary components of a complex vector, the feature vector is
\begin{equation}
\label{eq:tcnfeaturevector}
\boldsymbol\phi_i[m]=
\begin{bmatrix}
\boldsymbol u_i[m]\\
\mathcal Q(\boldsymbol q_i[m])\\
\big[\mathcal Q(\boldsymbol q_{\delta,i}[m])\big]_{\delta\in\mathcal D}
\end{bmatrix}
\in\mathbb R^{F\times1},
\end{equation}
where the delayed blocks are stacked in increasing order of $\delta$ and $F=5+8|\mathcal P|+8|\mathcal D|$. Their causal history is
\begin{equation}
\label{eq:tcnfeatures}
\boldsymbol\Phi_i[n]=
\begin{bmatrix}
\boldsymbol\phi_i[n-L_{\mathrm m}+1]&\cdots&\boldsymbol\phi_i[n]
\end{bmatrix}
\in\mathbb R^{F\times L_{\mathrm m}}.
\end{equation}

\begin{figure}[!t]
\centering
\includegraphics[width=0.999\linewidth]{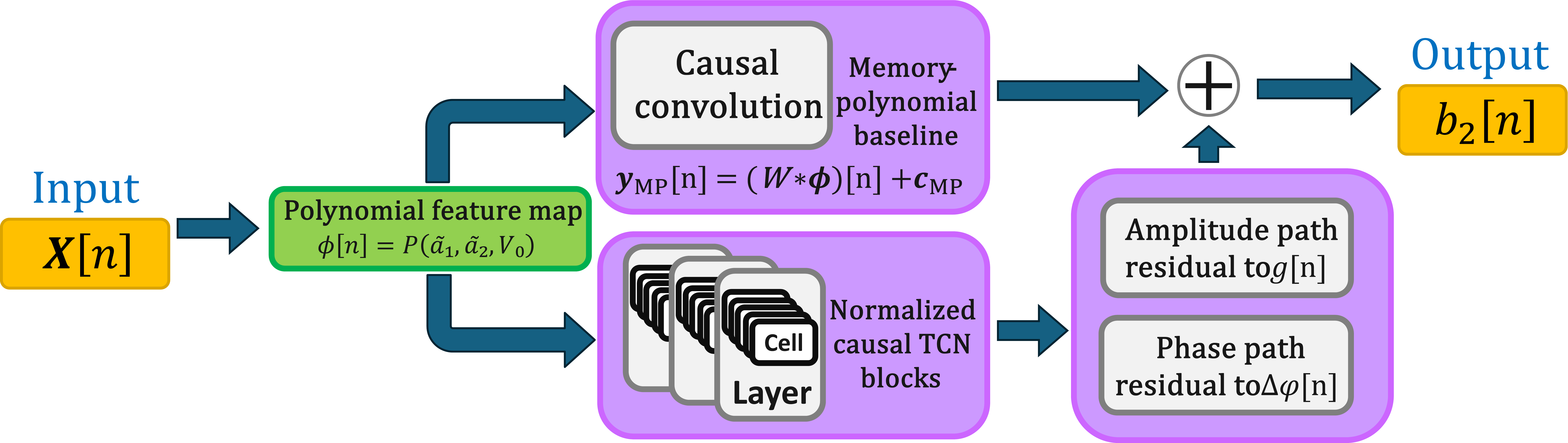}
\caption{Parallel polynomial--TCN network for PA output wave prediction.}
\label{fig:networknew}
\end{figure}

The memory-polynomial branch uses $L_{\mathrm{poly}}$ memory taps and predicts the current two-dimensional output through
\begin{equation}
\label{eq:tcnmp}
\boldsymbol{y}_{\mathrm{MP},i}[n]
=\sum_{\ell=0}^{L_{\mathrm{poly}}-1}
\boldsymbol{W}_{\ell}\boldsymbol{\phi}_{i}[n-\ell]
{}+\boldsymbol{c}_{\mathrm{MP}},
\end{equation}
where $\boldsymbol W_\ell\in\mathbb R^{2\times F}$, $\boldsymbol c_{\mathrm{MP}}\in\mathbb R^{2\times1}$, and $\boldsymbol y_{\mathrm{MP},i}[n]\in\mathbb R^{2\times1}$. In \eqref{eq:tcnmp}, delayed cross terms with $\ell+\delta\ge L_{\mathrm{poly}}$ are omitted, so all polynomial terms lie within the same memory window. The polynomial path is linear in the explicit nonlinear features and their delays. A causal convolution with kernel length $L_{\mathrm k}$ and dilation $d$ uses features at $n,n-d,\ldots,n-(L_{\mathrm k}-1)d$. The TCN corrects the dependence not captured by the finite polynomial expansion. Their outputs are added:
\begin{equation}
\label{eq:tcnoutput}
{
\boldsymbol{y}_{i}[n]
=\boldsymbol{y}_{\mathrm{MP},i}[n]
+\mathcal{R}_{\mathrm{TCN}}\!\left(
\boldsymbol{\Phi}_{i}[n]\right).}
\end{equation}
For each causal window, only the current output $\boldsymbol y_i[n]\in\mathbb R^{2\times1}$ is used. Fig.~\ref{fig:networknew} summarizes the architecture. Supervision uses the output magnitude $|\tilde b_{2i}[n]|$ and absolute phase $\angle\tilde b_{2i}[n]$. The predicted complex wave is reconstructed as
\begin{equation}
\label{eq:tcnreconstruction}
\widehat{\tilde b}_{2i}[n]
=\ln\!\left(1+\exp\!\left(g_i[n]\right)\right)
\exp\!\left\{j\!\left[
\angle\tilde a_{1i}[n]+\Delta\varphi_i[n]\right]\right\},
\end{equation}
The softplus function gives a nonnegative magnitude. The target records absolute output phase, whereas the network predicts phase relative to the current input wave.

The proposed network is fitted by a composite loss on minibatches of current output samples. The training objective is
\begin{equation}
\label{eq:tcnloss}
\begin{aligned}
\mathcal L={}&
\lambda_{\mathrm c}
\frac{\left\langle
|\widehat{\tilde b}_{2i}[n]-\tilde b_{2i}[n]|^2
\right\rangle_{\mathcal B}}{E_{\mathcal B}}\\
&+\lambda_{\mathrm a}
\frac{\left\langle
\big(|\widehat{\tilde b}_{2i}[n]|-|\tilde b_{2i}[n]|\big)^2
\right\rangle_{\mathcal B}}{E_{\mathcal B}}\\
&+\lambda_{\mathrm p}\left\langle
[\widehat P_b^{\rm dB}-P_b^{\rm dB}]^2
\right\rangle_{\mathcal B}\\
&+\lambda_{\varphi}\left\langle
w_{\varphi}\big[1-\cos\big(
\angle\widehat{\tilde b}_{2i}[n]-\angle\tilde b_{2i}[n]
\big)\big]
\right\rangle_{\mathcal B}\\
&+\lambda_{\mathrm g}\left\langle
[\widehat P_b^{\rm dB}-P_{\rm in}^{\rm dB}-G_{\max}]_+^2
\right\rangle_{\mathcal B},
\end{aligned}
\end{equation}

where $\langle\cdot\rangle_{\mathcal B}$ denotes the minibatch mean, and $P_b^{\rm dB}$, $\widehat P_b^{\rm dB}$, and $P_{\rm in}^{\rm dB}$ are the sample powers in dBm corresponding to $\tilde b_{2i}[n]$, $\widehat{\tilde b}_{2i}[n]$, and $\tilde a_{1i}[n]$, respectively. The energy normalization is $E_{\mathcal B}=\langle|\tilde b_{2i}[n]|^2\rangle_{\mathcal B}+\epsilon_E$, where $\epsilon_E>0$ is a numerical floor.

The five weighted terms penalize complex-waveform, linear-amplitude, power, circular-phase, and excess-gain errors, respectively. Here $[x]_+=\max\{x,0\}$, $G_{\max}$ is the allowed gain in dB, and $w_{\varphi}$ controls the phase contribution of low-energy samples. The gain term encodes prior knowledge of a plausible PA gain range as a physics-informed regularizer~\cite{Karniadakis2021PhysicsInformed}, while causal convolutions model temporal memory~\cite{Ma2023TCN}.

\subsubsection{Fully Connected Network for Average DC Power}
\begin{figure}[!t]
\centering
\includegraphics[width=0.75\linewidth]{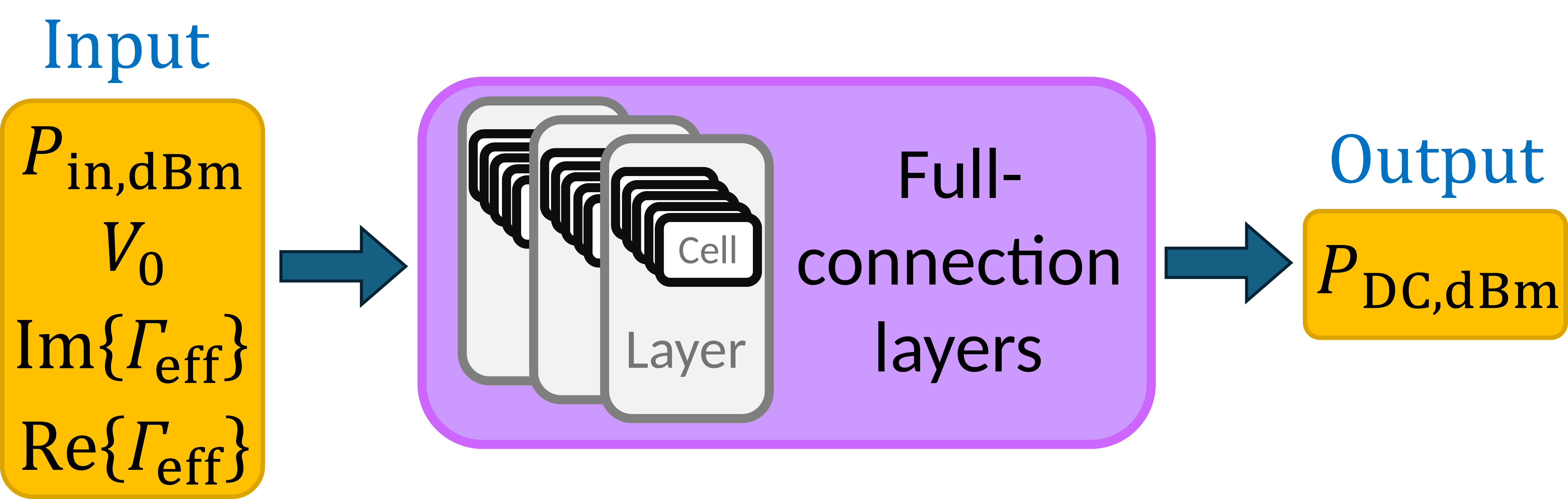}
\caption{Fully connected network for average DC-power prediction from input power, bias voltage, and the effective load reflection coefficient.}
\label{fig:pdcnetworknew}
\end{figure}

The DC-power model operates on averaged load-pull conditions rather than waveform samples. For a converged record of $N_{\mathrm s}\in\mathbb{N}$ samples at PA port $i$, the equivalent load reflection coefficient is the least-squares relation between the reflected and output complex-baseband waves:
\begin{equation}
\label{eq:pdceffectivegamma}
\Gamma_{\mathrm{eff},i}=
\frac{\sum_{n=1}^{N_{\mathrm s}}
\tilde b_{2i}^{*}[n]\tilde a_{2i}[n]}
{\sum_{n=1}^{N_{\mathrm s}}|\tilde b_{2i}[n]|^2}
\in\mathbb{C}.
\end{equation}
By Parseval's identity, it can equivalently be evaluated over the complete spectra. Both waves use the same PA-port reference plane. For branch $i$, the network mapping is
\begin{equation}
\label{eq:newpdc}
\widehat P_{\mathrm{DC,dBm},i}
=\mathcal{N}_{\mathrm{DC}}\!\left(
\begin{bmatrix}
P_{\mathrm{in},i},
V_{0i},
\operatorname{Im}\{\Gamma_{\mathrm{eff},i}\},
\operatorname{Re}\{\Gamma_{\mathrm{eff},i}\}
\end{bmatrix}\right)\in\mathbb{R},
\end{equation}
The output $\widehat P_{\mathrm{DC,dBm},i}$ predicts the operating-point average $V_{0i}\bar I_{0i}$. Fig.~\ref{fig:pdcnetworknew} shows the fully connected network for average DC-power prediction. The DC regressor minimizes 
\begin{equation}
\label{eq:DCloss}
\mathcal L_{\mathrm{DC}}=\langle(\widehat P_{\mathrm{DC,dBm}}-P_{\mathrm{DC,dBm}})^2\rangle,
\end{equation}
where the mean is over its fitting conditions.

\subsection{Circuit-Based Load-Pull Data and Configuration}
\label{sec:simloadpullnew}
\begin{figure}[!t]
\centering
\includegraphics[width=\linewidth]{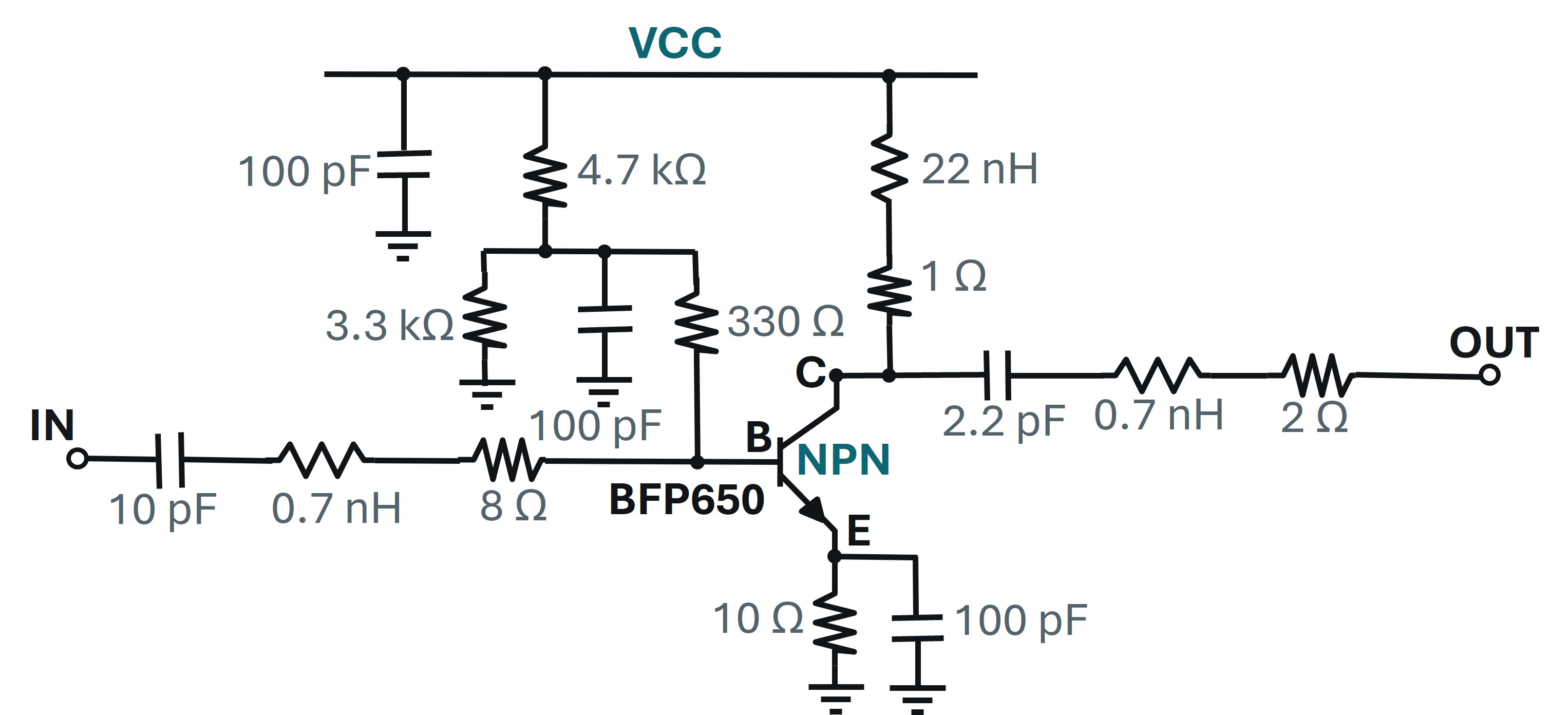}
\caption{BFP650 physics-based circuit PA model implemented in \textsc{Simscape Electrical}.}
\label{fig:simpa}
\end{figure}

The circuit reference is a 2.4-GHz BFP650 NPN transistor PA with a Simulation Program with Integrated Circuit Emphasis (SPICE)-compatible Gummel--Poon device model. Its semiconductor-device and circuit equations are solved in \textsc{Simscape Electrical}. Fig.~\ref{fig:simpa} shows the bias network, RF coupling capacitors, input/output matching elements, collector choke, and 50-$\Omega$ power-wave reference.

The network training data are from the simulated, modulated load-pull data. The data set uses 11 values of $V_0$ over the range $V_0\in[2.5,3.5]$ V with a 0.1-V step, and 11 values of $P_{\mathrm{in}}$ over the range $P_{\mathrm{in}}\in[-15,-5]$ dBm with a 1-dB step. For each condition, 
\begin{equation}
\label{eq:fixgamma}
\tilde a_2[n]=\Gamma_{\rm F}\tilde b_2[n],
\end{equation}
which evaluates each condition at 67 frequency-independent (constant) reflection coefficients with $|\Gamma|\leq0.6$. The excitation is a 20-MHz quadrature phase-shift keying (QPSK)/OFDM waveform at 2.4 GHz and 80 MS/s. The RF time step, startup duration, and circuit-solver settings are given in Section S-III of the supplementary material. For each reflection operating point, the mean supply power is recorded.

\subsection{Model Training and Configuration}
\label{sec:trainingcasesnew}
The synchronized I/Q records train the waveform model, while operating-point input power, bias, load coefficient, and average DC power train the DC regressor. Tables S1 and S2 in Section S-II of the supplementary material give the PCN architecture, loss weights, and training settings. The polynomial orders and explicit cross delays give $F=69$ real input features. PCN and the standalone polynomial baselines use the same polynomial terms, orders, 11-sample polynomial memory, cross delays, and magnitude limit. These settings give $K_{\mathrm{poly}}=324$ distinct complex polynomial basis terms. PCN uses their real and imaginary components for its two real outputs. The correction TCN uses a 32-sample causal window. Its layer configuration is given in Section S-II of the supplementary material.

The polynomial basis functions and delays are specified before training. At each minibatch, gradients of the common loss in \eqref{eq:tcnloss} are backpropagated through the complex-wave reconstruction to the polynomial coefficients $\{\boldsymbol W_\ell\}$, $\boldsymbol c_{\mathrm{MP}}$, and all TCN parameters. These parameters are updated together in the same Adam step~\cite{Kingma2015Adam}. The phase loss uses output-energy weights, $w_{\varphi}=|\tilde b_{2i}[n]|^2/\max\{\langle|\tilde b_{2i}[n]|^2\rangle_{\mathcal B},\epsilon_{\varphi}\}$, with a small positive energy floor $\epsilon_{\varphi}$, so near-zero output samples do not dominate phase fitting.

The polynomial-only and TCN-only models provide baselines for the proposed PCN. The polynomial baseline uses the same waveform monomials, orders, memory taps, cross delays, and magnitude limit as PCN, with separately identified coefficients. Its coefficient network takes bias and RF input power and predicts complex coefficients that directly reconstruct the complex output wave. 
The polynomial formulation and coefficient-network configuration are given in Section S-II of the supplementary material. The TCN-only baseline omits the parallel polynomial branch and uses a causal TCN to predict the same magnitude-preactivation and relative-phase outputs from the incident and reflected waves and bias. The training objective and settings are kept the same. The polynomial baseline (Poly-F), TCN-only baseline (TCN-F), and proposed model (PCN-F) are all trained on the constant-$\Gamma$ load-pull data.

The DC-regressor layer widths and fitting settings are given in Section S-II of the supplementary material. The fully connected network (FCN-DC) is trained by all constant-$\Gamma$ load-pull data.

\subsection{PA-Level Validation Results}
\label{sec:pavalidationnew}
Table~\ref{tab:nmsenew} compares the complex output-wave NMSE at constant-load operating points with different input powers and biases. Poly-F has the largest errors and the greatest variation across the cases. TCN-F improves accuracy at every operating point, while PCN-F consistently achieves the lowest NMSE. The improvement over both standalone baselines supports the combined use of explicit polynomial features and a causal TCN correction for waveform prediction across the tested operating conditions. The output-wave PSDs for Cases 1 and 4 are shown in Fig. S1 in Section S-III of the supplementary material.

\begin{table}[!t]
\caption{BFP650 waveform-model configurations and PA-level output NMSE}
\label{tab:nmsenew}
\setlength{\tabcolsep}{8.8pt}
\begin{tabular}{lcccc}
\hline\hline
Model & Case 1 & Case 2& Case 3 & Case 4\\ \hline
Poly-F & $-32.2$\,dB & $-34.2$\,dB& $-30.6$\,dB & $-31.2$\,dB\\
TCN-F & $-38.8$\,dB & $-36.5$\,dB& $-37.4$\,dB & $-38.6$\,dB\\
PCN-F & $-41.4$\,dB & $-38.1$\,dB& $-39.6$\,dB & $-41.0$\,dB\\\hline\hline
\end{tabular}\\\vspace{1mm}

Case 1: $P_{\rm in} = -13.5$\,dBm, $V_0=2.55$\,V, $\Gamma = 0.4e^{-j\pi/4}$.\\
Case 2: $P_{\rm in} = -11.5$\,dBm,  $V_0=2.85$\,V, $\Gamma = 0.2e^{j\pi/2}$.\\
Case 3: $P_{\rm in} = -9.5$\,dBm, $V_0=3.05$\,V, $\Gamma = 0.3e^{-j\pi/2}$.\\
Case 4: $P_{\rm in} = -7.5$\,dBm,  $V_0=3.35$\,V, $\Gamma = 0.1e^{j\pi/4}$.
\end{table}

\begin{figure}[!t]
\centering
\subfigure[]{\includegraphics[width=0.48\linewidth]{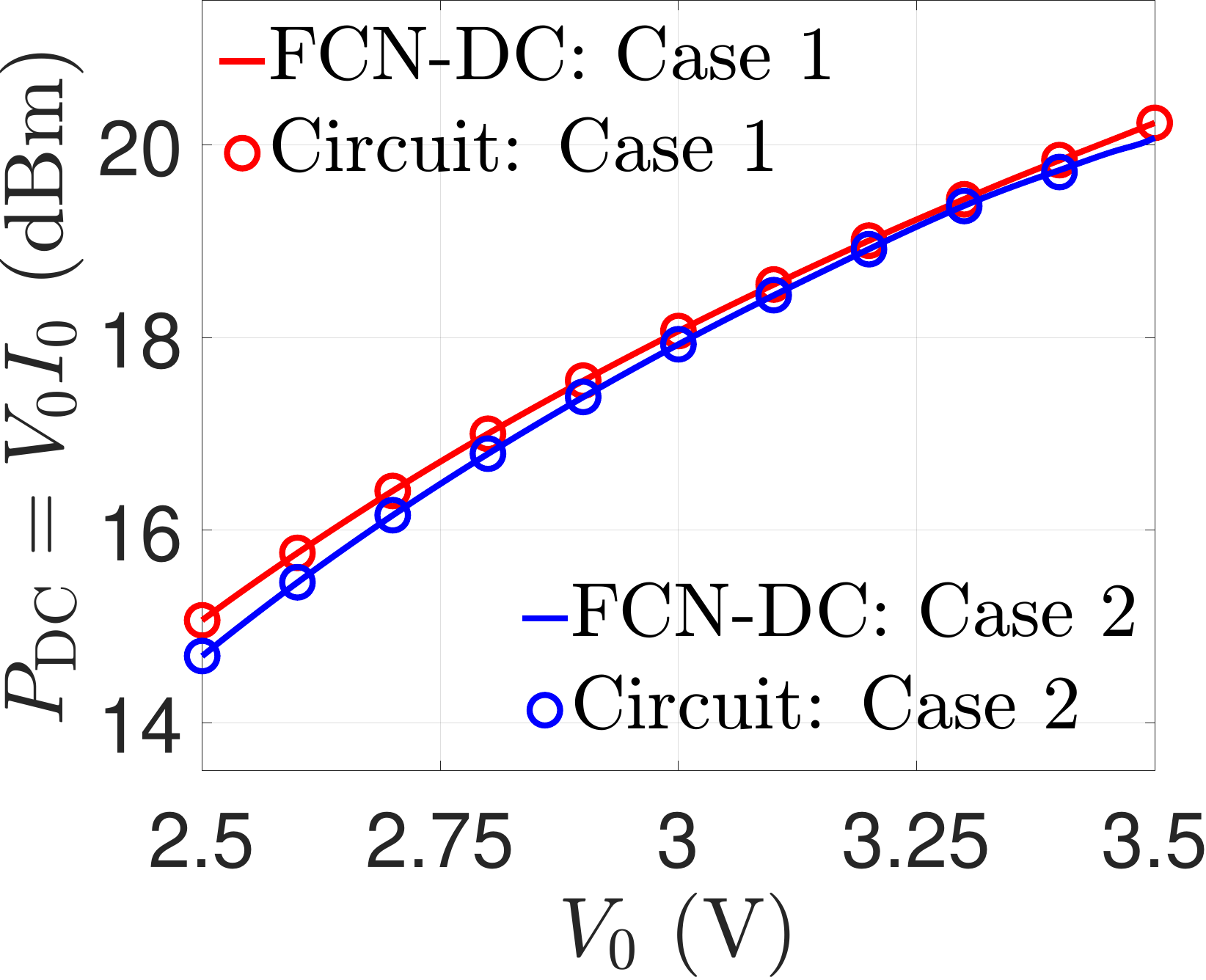}}
\subfigure[]{\includegraphics[width=0.48\linewidth]{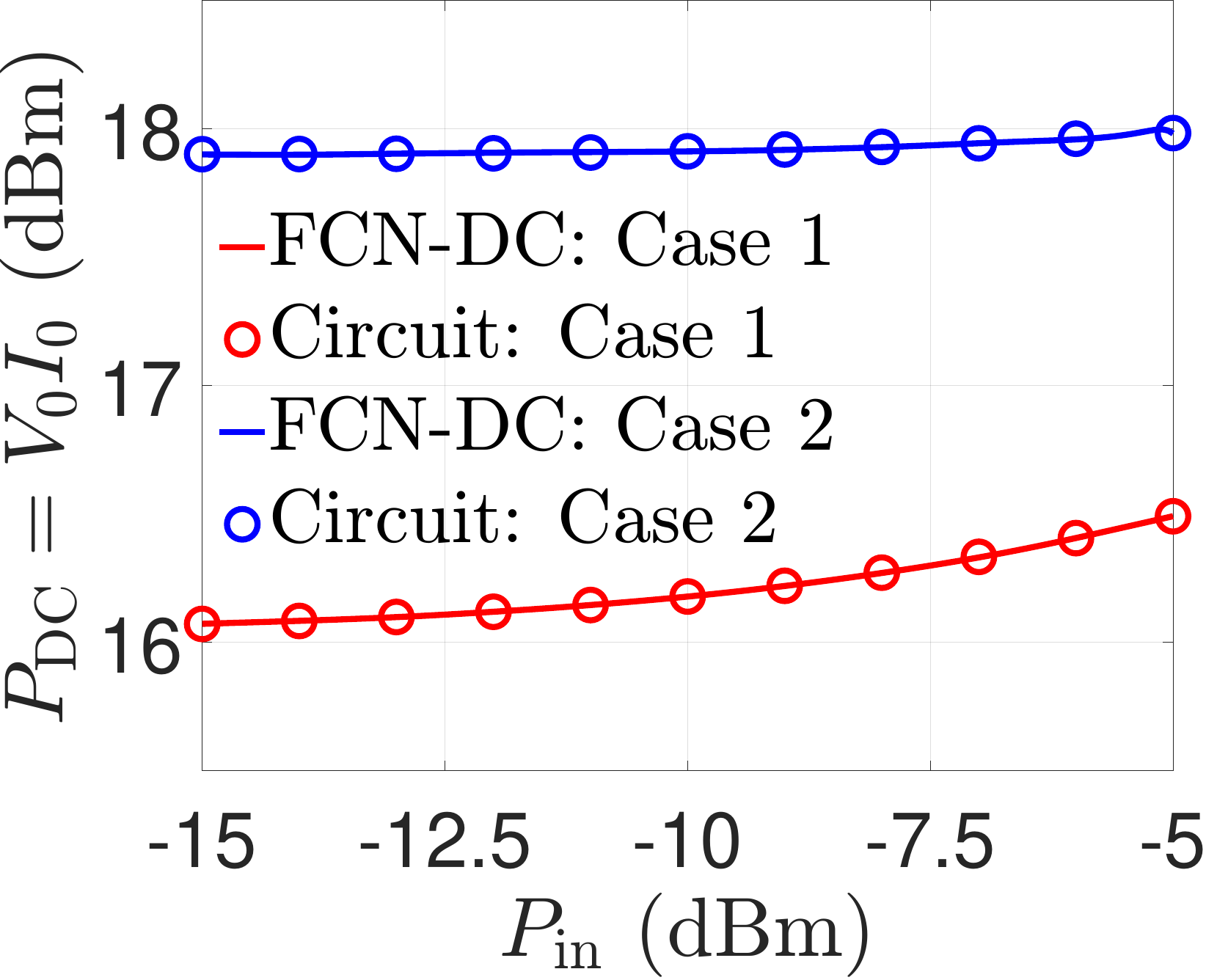}}
\caption{DC Power $P_{\rm DC}$ for (a) Case 1: $P_{\rm in} = -6.0$\,dBm, $\Gamma = 0$ and Case 2: $P_{\rm in} = -10.0$\,dBm, $\Gamma = 0.4e^{-j4\pi/13}$ and (b) Case 1: $V_0=2.7$\,V, $\Gamma = 0$ and Case 2: $V_0=3.0$\,V, $\Gamma = 0.4e^{-j4\pi/13}$.}
\label{fig:PADCvalidation}
\end{figure}

Fig.~\ref{fig:PADCvalidation} compares FCN-DC with the circuit reference over bias and input-power sweeps at the specified constant-$\Gamma$ loads. The predicted curves closely follow the circuit results in both sweeps. Over the plotted ranges, DC power changes more strongly with bias than with input power for this circuit reference.

\section{Full-Link Validation of PA--Antenna Array Performance}
\label{sec:fulllinkvalidationnew}
This section verifies the behavioral full link for prescribed array excitations and PA biases against an independently solved BFP650 circuit transient. After specifying the antenna and receiver configuration, frequency-selective (broadband) load-pull data are introduced to represent the loads associated with array beamforming. The comparisons cover waveforms, directional radiation and communication metrics, DC power, and solver convergence.

\subsection{Antenna Array}
\label{sec:confignew}
\begin{figure}[!t]
\centering
\subfigure[]{\includegraphics[width=0.72\linewidth]{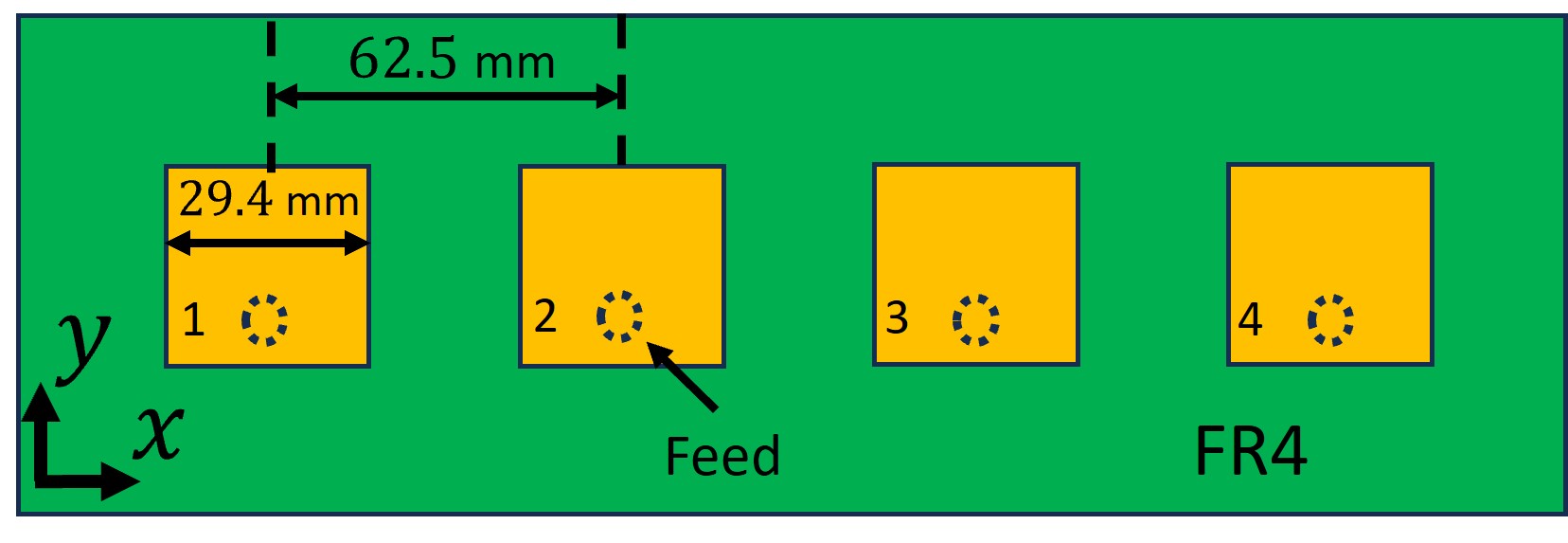}}
\subfigure[]{\includegraphics[width=0.48\linewidth]{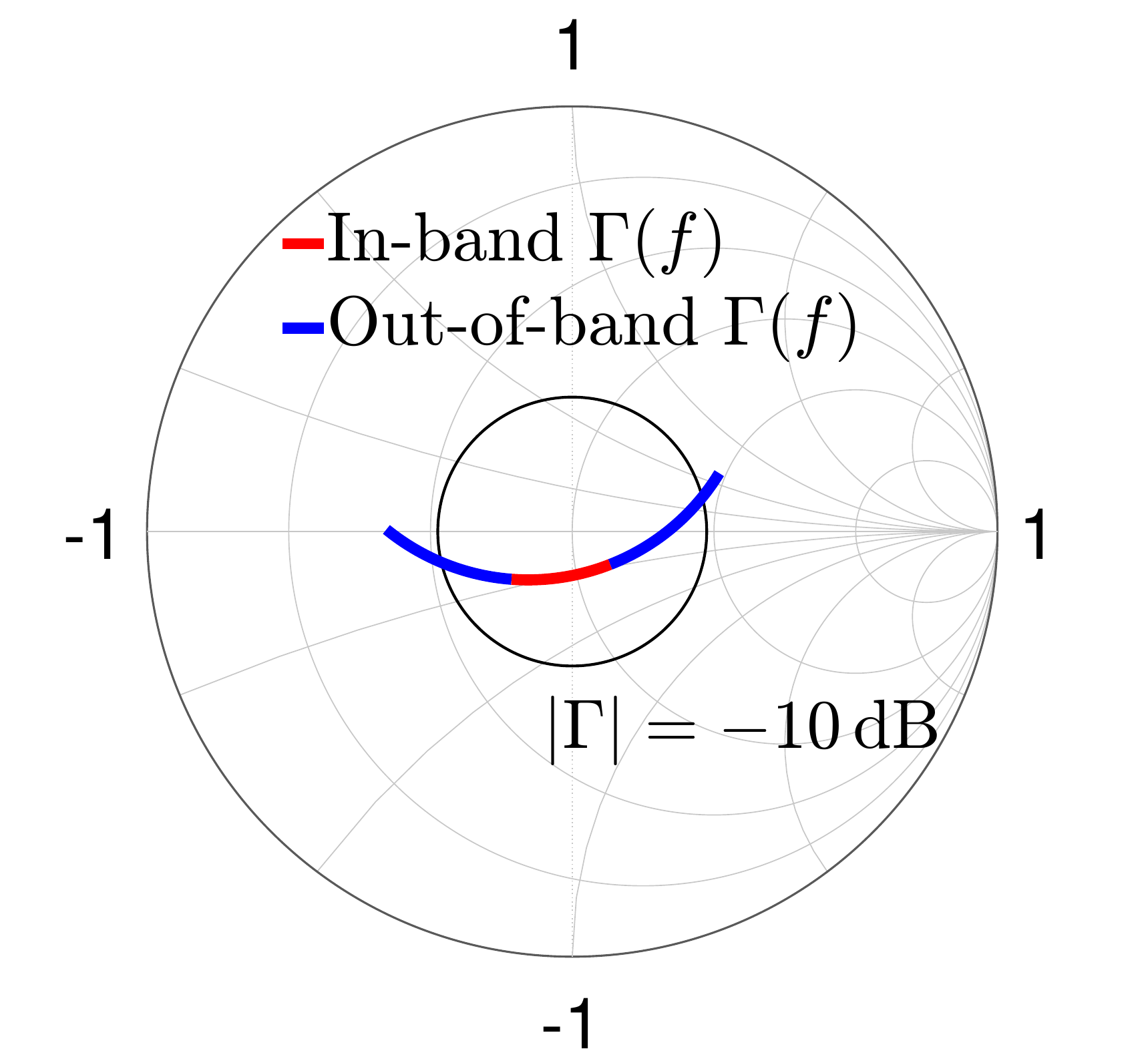}}
\subfigure[]{\includegraphics[width=0.48\linewidth]{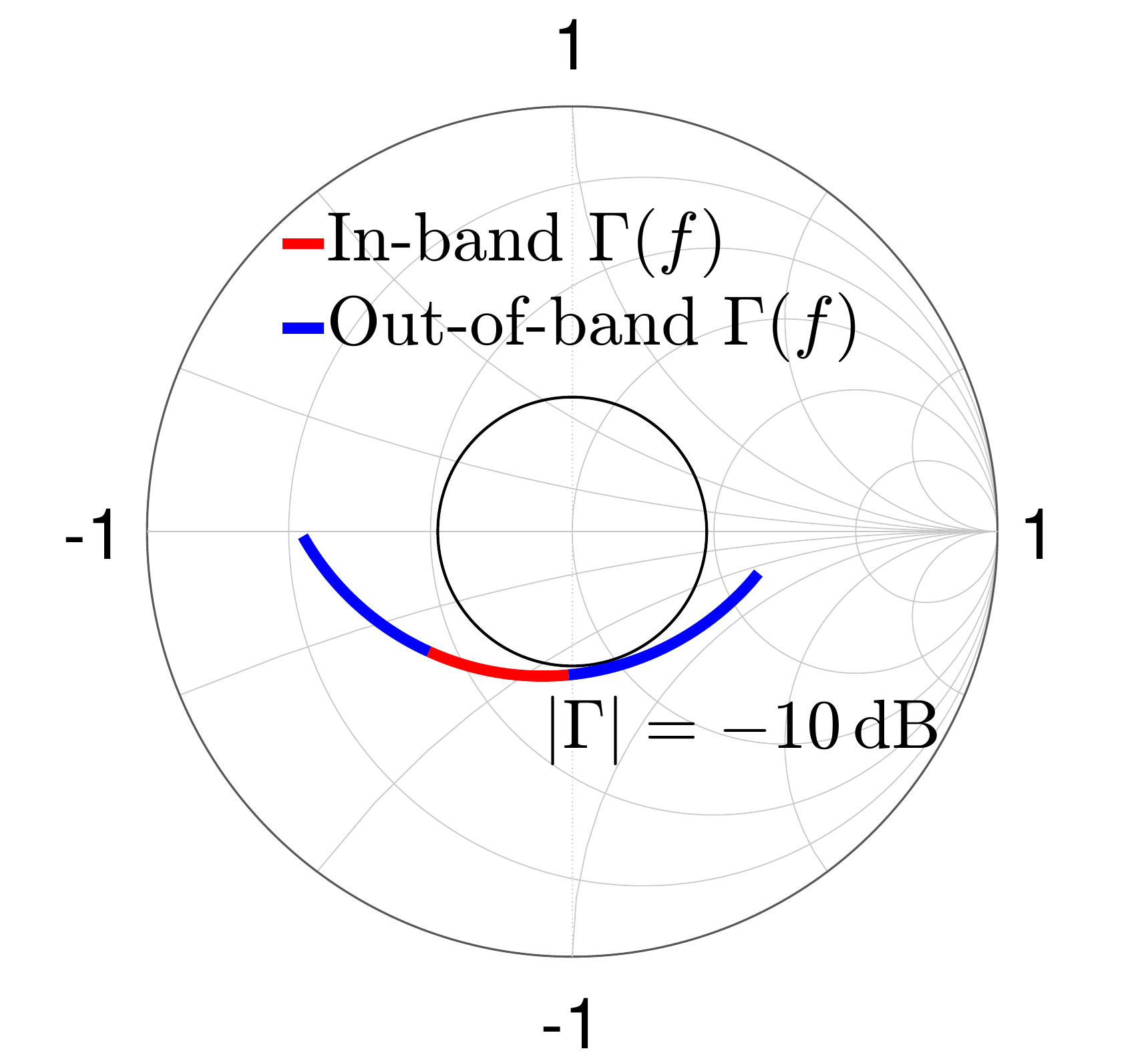}}
\caption{(a) Four-element patch array. Active reflection coefficients for (b) a $12^\circ$ beam at element 1 and (c) a $42^\circ$ beam at element 3. Red and blue indicate the in-band and out-of-band intervals, respectively. The black circle denotes $20\log_{10}|\Gamma|=-10$ dB.}
\label{fig:antennanew}
\end{figure}

The four-element patch array in Fig.~\ref{fig:antennanew}(a) has a 1.6-mm FR-4 substrate with $\varepsilon_r=4.3$ and four $29.4\times29.4$ mm$^2$ vertically polarized patches operating at 2.4 GHz. The individual-port $-10$-dB impedance bandwidth is approximately 50 MHz, the peak element gain is approximately 3.7 dBi, and the H-plane 3-dB beamwidth is approximately $90^\circ$. The antenna S-parameters and EEPs are given in Fig. S3 in Section S-III of the supplementary material.

\subsection{Common Excitation and Receiver Configuration}
The full-link studies use a 2.4-GHz carrier, 20-MHz HT20 QPSK/OFDM excitation, and 80-MS/s sampling. The receiver record contains 1600 samples after cyclic warm-up. The reported results set $n_{\mathrm r}(t)=0$, so EVM and ACLR quantify transmitter, coupling, and radiation effects. The receiver response follows Section~\ref{sec:receiverprocessingnew}, and the receiver is located at $r=10$\,m and $(\theta_0,\phi_0)=(20^\circ,0^\circ)$. Known-grid least-squares equalization and pilot-based CPE correction follow Section S-I of the supplementary material. ACLR uses a 20-MHz main channel, adjacent-channel centers at $\pm20$ MHz.

\subsection{Data Acquisition and Model Training}
Beam steering changes each element's active reflection coefficient through mutual coupling. Fig.~\ref{fig:antennanew}(b) and (c) show two such loads over 80 MHz centered at 2.4 GHz. Red denotes the 20-MHz signal band, and blue denotes the remaining 60 MHz. The trajectories vary within and outside the signal band, showing that the load impedance cannot be treated as frequency independent. This frequency dependence changes the reflected-wave history presented to the PA. Broadband load-pull data are therefore needed to represent these frequency-selective array feedback conditions in training.

For a frequency-selective load, the reflected wave satisfies
\begin{equation}
\label{eq:broadbandloadtrainingnew}
\tilde a_2[n]=(h_{\Gamma_{\rm B}}*\tilde b_2)[n],
\qquad
\mathcal F\{h_{\Gamma_{\rm B}}\}(\nu)=\Gamma_{\rm B}(f_0+\nu).
\end{equation}
where $\nu$ is the baseband frequency offset and the convolution describes the load dynamics. To generate the broadband loads, equal-amplitude, frequency-flat excitations with a progressive inter-element phase steer the array from $0^\circ$ to $60^\circ$ in $6^\circ$ steps. For each angle, the phase increment is selected so that the combined EEPs give a beam peak in the target direction at 2.4 GHz. The active reflection coefficient at element $i$ is $\Gamma_i(f)={\sum_{j=1}^{4}S_{ij}(f)w_j}/{w_i}$, where $w_i$ is the complex excitation weight at antenna port $i$. The four element responses at these 11 angles provide $4\times11=44$ broadband load responses per bias--input-power condition. The $V_0$ and $P_{\mathrm{in}}$ sweeps are the same as for constant-$\Gamma$ load-pull in Section~\ref{sec:simloadpullnew}.

Using the training procedures in Section~\ref{sec:trainingcasesnew}, Poly-B and PCN-B are fitted to the broadband data, whereas PCN-C uses both constant-$\Gamma_{\rm F}$ and broadband-$\Gamma_{\rm B}(f)$ data. Together with Poly-F and PCN-F as a reference, these give five configurations for comparing PA-level waveform accuracy and the full-link performance.

\subsection{Validation Results}
\label{sec:simvalidationnew}
\subsubsection{PA-Level Accuracy under Broadband Loading}
Table~\ref{tab:nmsenewbroad} reports output-wave NMSE for two broadband loads. Broadband identification improves the polynomial model, although both polynomial baselines have larger errors in Case 2. PCN-B and PCN-C give the lowest errors, with PCN-B slightly more accurate in these PA-level tests. Additional broadband-load PSD comparisons are given in Fig. S2 in Section S-III of the supplementary material.
\begin{table}[!t]
\caption{PA-level output-wave NMSE under broadband loading}
\label{tab:nmsenewbroad}
\footnotesize
\setlength{\tabcolsep}{9.5pt}
\begin{tabular}{llcc}
\hline\hline
Model & Identification data & Case 1 & Case 2\\ \hline
Poly-F & Constant $\Gamma_{\rm F}$ & $-23.8$\,dB& $-16.6$\,dB\\
Poly-B & Broadband $\Gamma_{\rm B}(f)$ & $-30.6$\,dB& $-19.5$\,dB\\
PCN-F & Constant $\Gamma_{\rm F}$& $-22.6$\,dB& $-18.4$\,dB\\
PCN-B & Broadband $\Gamma_{\rm B}(f)$ & $-37.4$\,dB& $-37.9$\,dB\\
PCN-C & Constant and broadband & $-36.9$\,dB& $-36.6$\,dB\\ \hline\hline
\end{tabular}\\\vspace{1mm}

Case 1: $P_{\rm in} = -13.5$\,dBm, $V_0=2.55$\,V, $\Gamma(f)$ of Patch 1 with beam to $32^\circ$.\\
Case 2: $P_{\rm in} = -7.5$\,dBm,  $V_0=3.35$\,V, $\Gamma(f)$ of Patch 1 with beam to $45^\circ$
\end{table}

\subsubsection{Full-Link Waveform and Radiation Results}
Four instances of the BFP650 PA circuit are connected to a passive realization of the four-port antenna S-parameters to form the circuit reference. All compared full links use the same excitation, bias, receiver, and spectral-estimation settings. The behavioral models use Algorithm~\ref{alg:newforward} with $\rho=0.4$ and $\epsilon_{\mathrm{abs}}=0.01\,\sqrt{\mathrm W}$, $\epsilon_{\mathrm{rel}}=0.01$.

Table~\ref{tab:fullinknew} compares the circuit transient and five behavioral full links for two excitation and bias configurations. All five models predict target-direction EIRP within $0.3$\,dB of the circuit reference. PCN-C gives the lowest output-wave NMSE and closely reproduces the circuit EVM in both cases. PCN-B has slightly smaller ACLR errors, but larger complex-waveform errors. Unlike the PA-level broadband tests, Poly-B improves on Poly-F only in full-link Case 1 and has substantially larger waveform error in Case 2.
\begin{table}[!t]
\caption{BFP650 PA--antenna full-link comparisons}
\label{tab:fullinknew}
\footnotesize
\setlength{\tabcolsep}{2.1pt}
Case 1: $\boldsymbol{V}_{0}^{\mathsf T}=[2.55,2.55,2.55,2.55]$\,V\\
$\boldsymbol A_{\mathrm f}^{\mathsf T}=[0.2113e^{-j0},0.2371e^{-j\pi/3},0.2239e^{-j2\pi/3},0.1778e^{-j\pi}]$\,$\sqrt{\rm mW}$ 

\begin{tabular}{lcccccc}
\hline\hline
Model & $b_2$ NMSE& EIRP  & EVM & ACLR  & Iterations & Runtime\\ \hline
Circuit &--        & $22.0$\,dBm & $10.0\,\%$ & $26.9$\,dB  & Transient & $1.4\times10^4$\,s\\
Poly-F& $-21.5$\,dB& $22.1$\,dBm& $8.1\,\%$ & $28.9$\,dB & $10$ & $0.4$\,s\\
Poly-B& $-26.5$\,dB& $21.9$\,dBm & $8.9\,\%$ & $28.5$\,dB & $10$ &$0.4$\,s\\
PCN-F& $-20.9$\,dB & $22.2$\,dBm& $8.6\,\%$ & $28.5$\,dB & $10$ & $1.1$\,s\\
PCN-B& $-21.8$\,dB & $21.8$\,dBm & $10.0\,\%$ & $27.0$\,dB & $72$ & $5.8$\,s\\
PCN-C& $-30.8$\,dB & $22.1$\,dBm & $9.8\,\%$ & $27.1$\,dB  & $10$ & $1.1$\,s\\ \hline\hline
\end{tabular}\\\vspace{1mm}

Case 2: $\boldsymbol{V}_{0}^{\mathsf T}=[2.5,2.9,3.0,2.8]$\,V\\
$\boldsymbol A_{\mathrm f}^{\mathsf T}=[0.4217e^{-j0},0.2371e^{-j\pi/3},0.3350e^{-j2\pi/3},0.4732e^{-j\pi}]$\,$\sqrt{\rm mW}$

\begin{tabular}{lcccccc}
\hline\hline
Model & $b_2$ NMSE& EIRP  & EVM & ACLR  & Iterations & Runtime\\ \hline
Circuit&--          & $26.3$\,dBm & $10.9\,\%$ & $26.0$\,dB  & Transient & $1.4\times10^4$\,s\\
Poly-F& $-18.3$\,dB & $26.4$\,dBm& $10.6\,\%$ & $26.5$\,dB & $10$ & $0.4$\,s\\
Poly-B& $-11.0$\,dB & $26.5$\,dBm & $11.4\,\%$ & $27.4$\,dB & $27$ &$0.8$\,s\\
PCN-F& $-18.9$\,dB & $26.5$\,dBm& $11.2\,\%$ & $26.2$\,dB & $10$ & $1.1$\,s\\
PCN-B& $-16.6$\,dB & $26.0$\,dBm & $12.3\,\%$ & $25.9$\,dB & $96$ & $7.8$\,s\\
PCN-C& $-31.6$\,dB & $26.3$\,dBm & $10.9\,\%$ & $26.2$\,dB  & $10$ & $1.1$\,s\\ \hline\hline
\end{tabular}\\\vspace{1mm}
\end{table}

\begin{figure}[!t]
\centering
\subfigure[]{\includegraphics[width=0.48\linewidth]{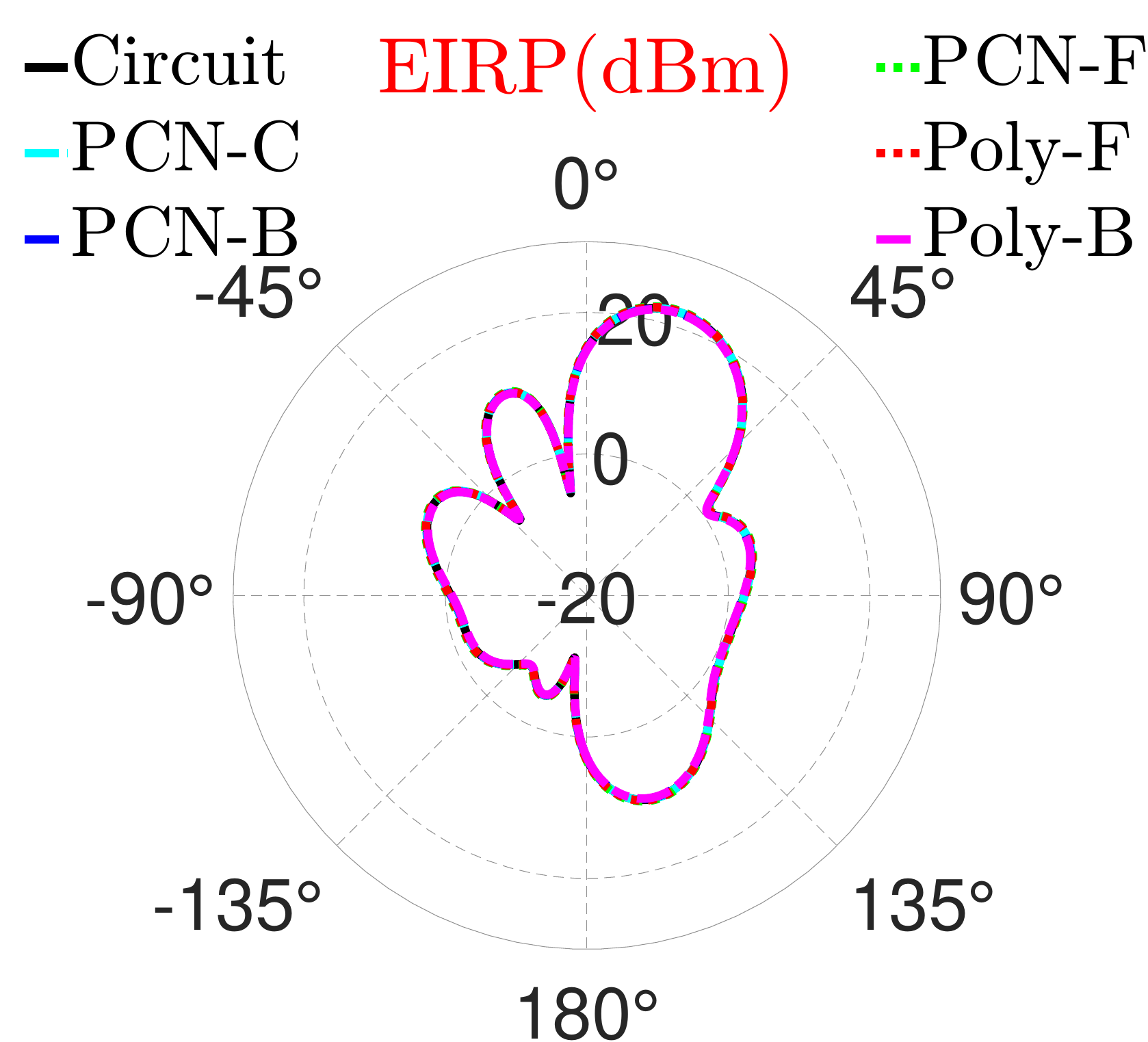}}
\hfill
\subfigure[]{\includegraphics[width=0.48\linewidth]{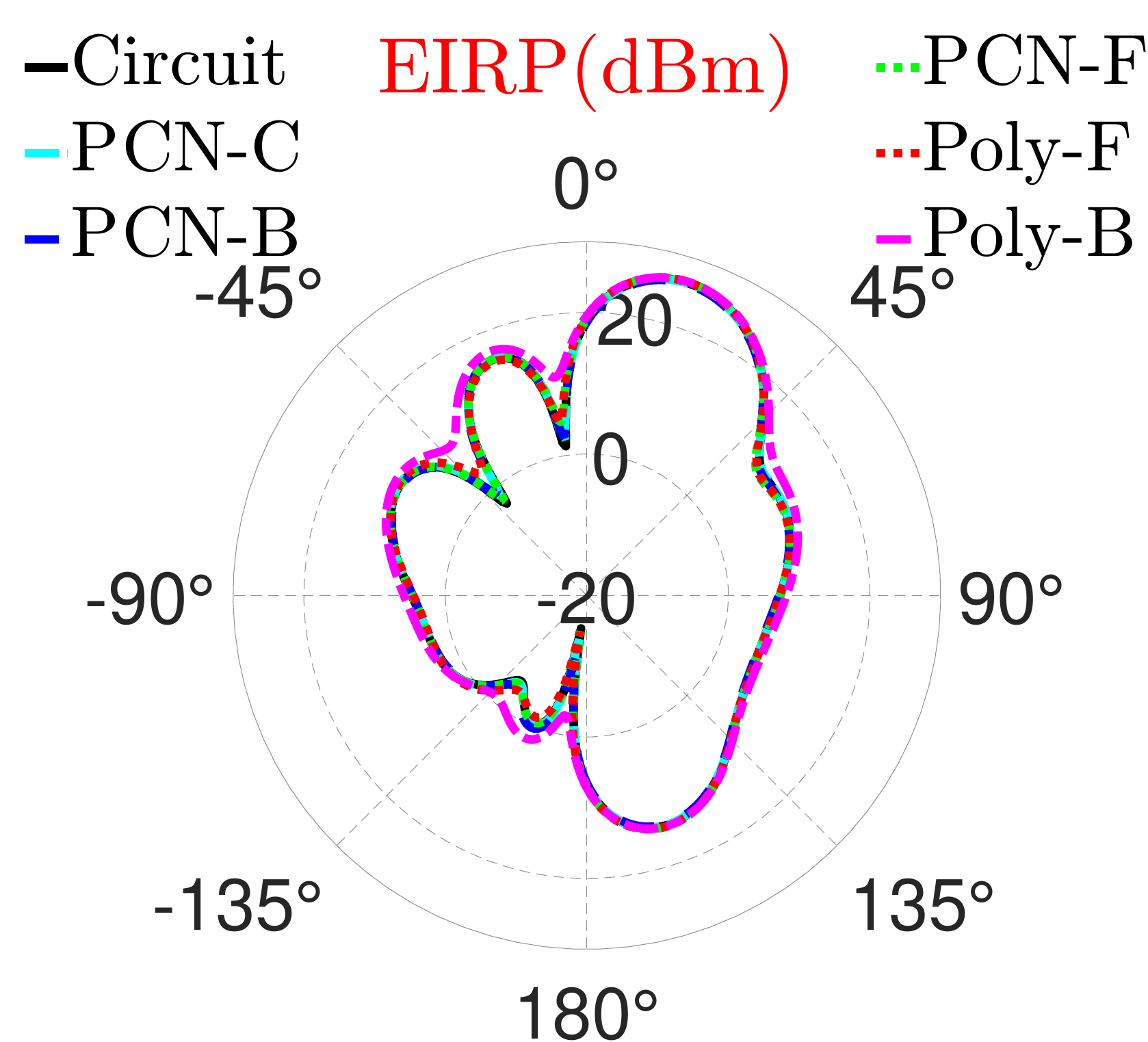}}
\hfill
\subfigure[]{\includegraphics[width=0.48\linewidth]{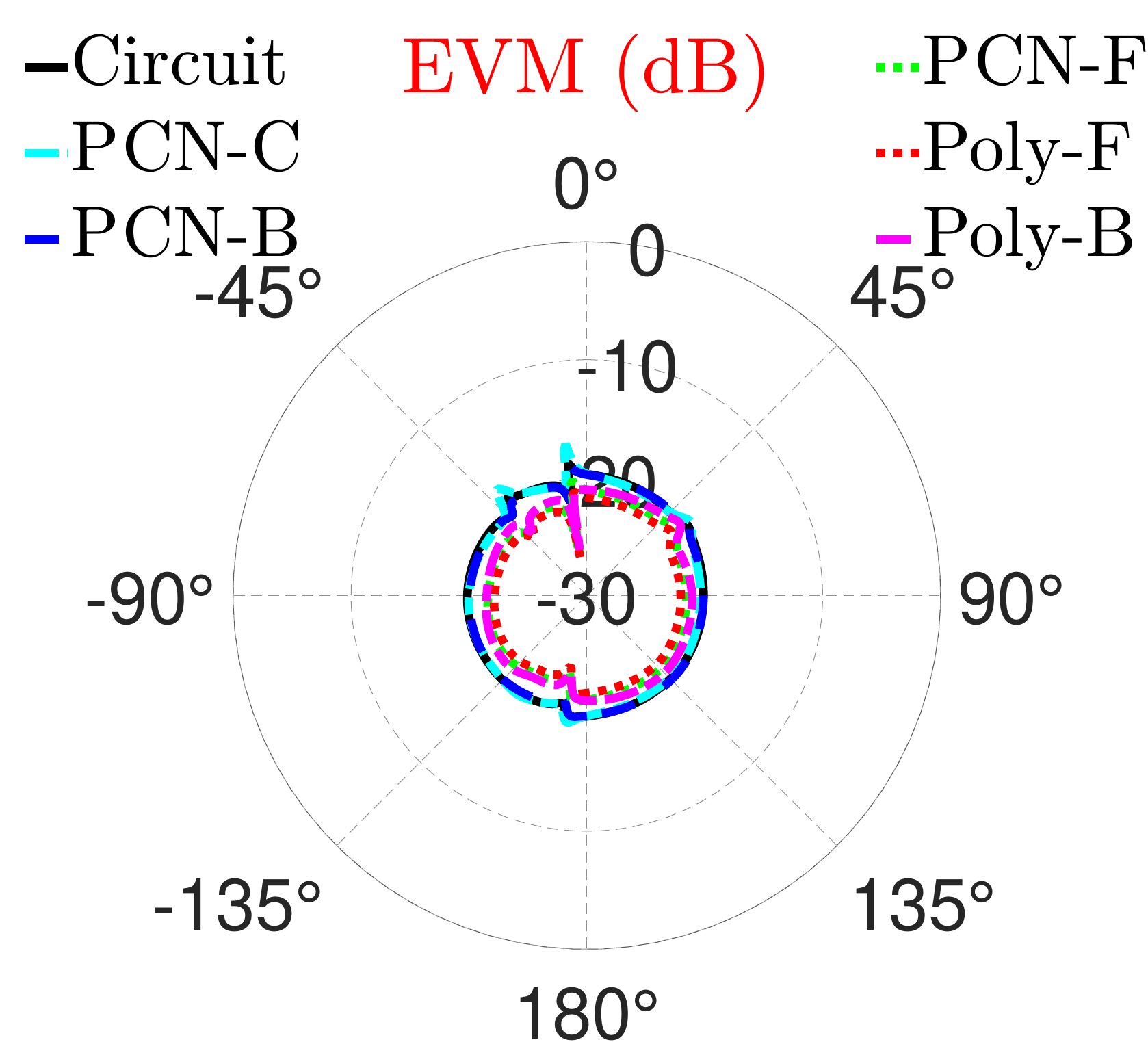}}
\hfill
\subfigure[]{\includegraphics[width=0.48\linewidth]{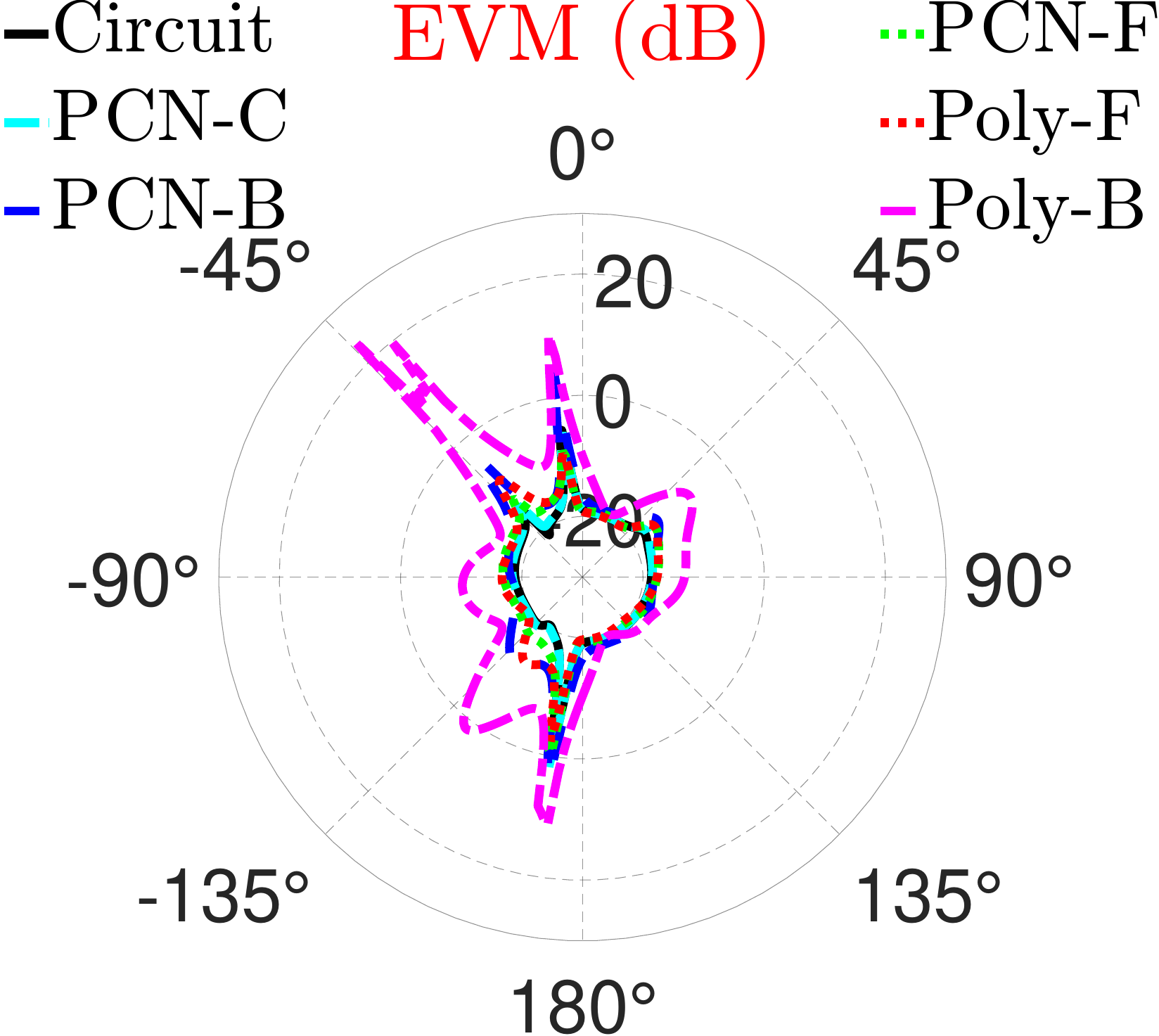}}
\hfill
\subfigure[]{\includegraphics[width=0.48\linewidth]{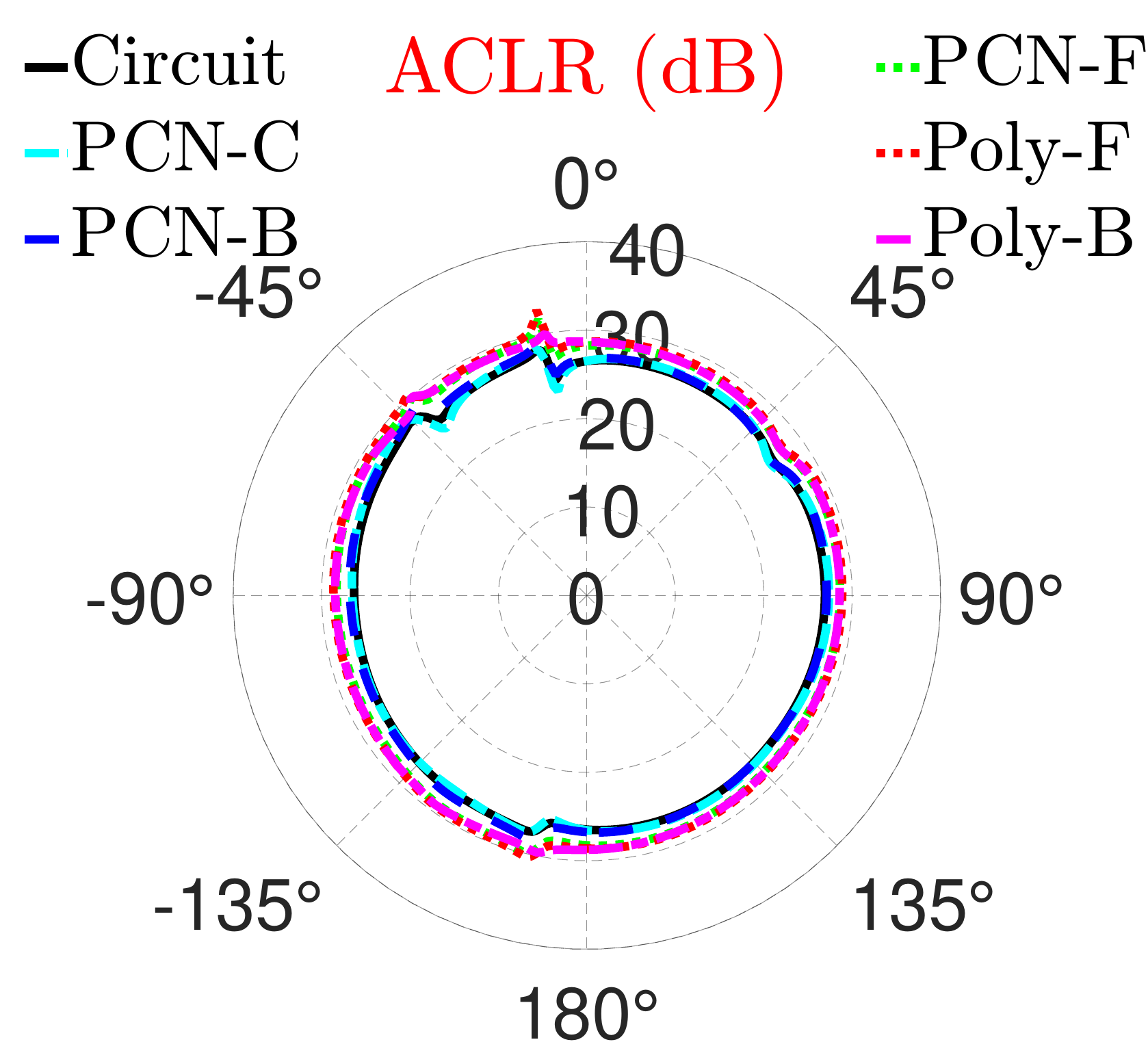}}
\hfill
\subfigure[]{\includegraphics[width=0.48\linewidth]{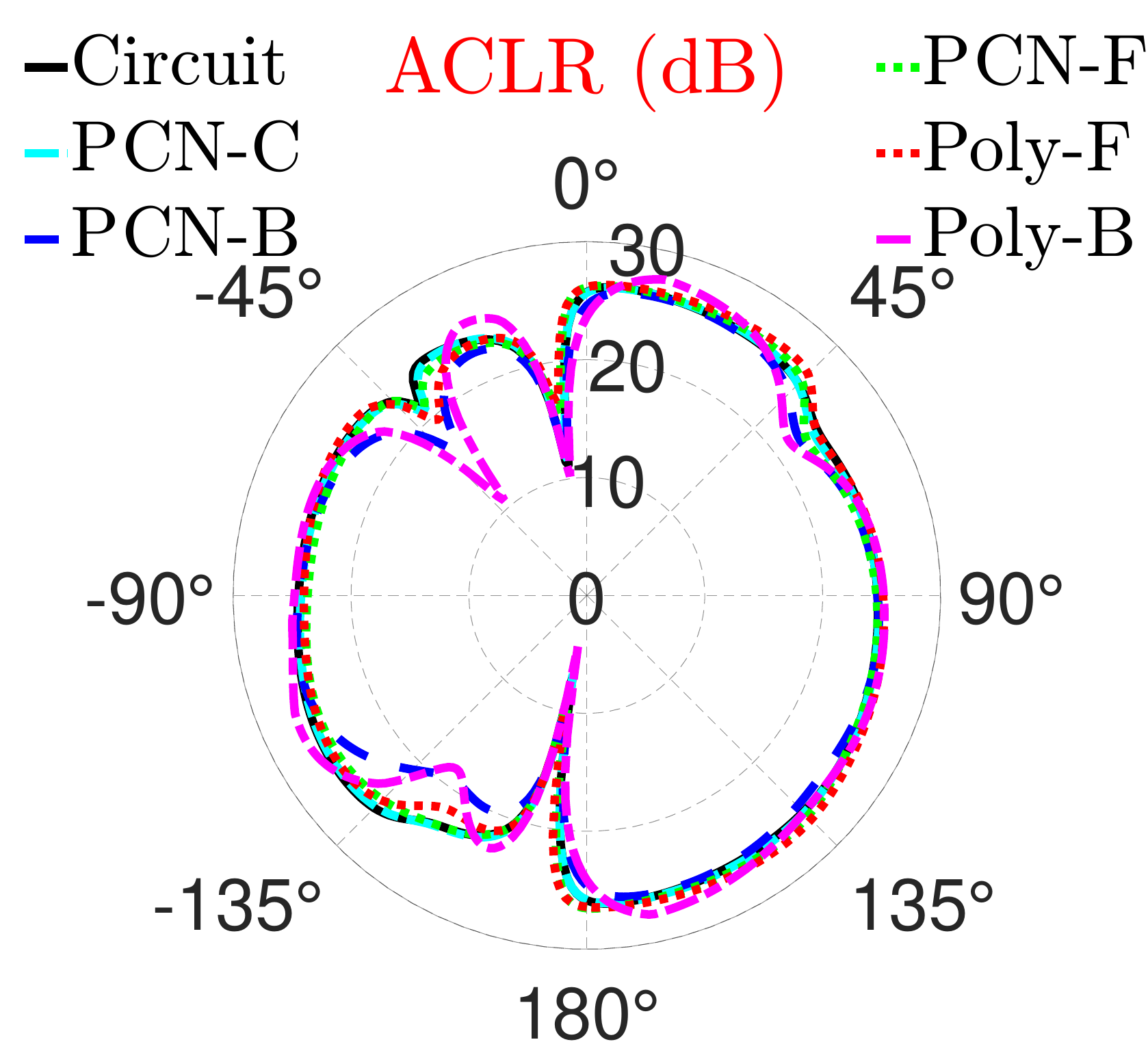}}
\caption{Directional EIRP, EVM, and ACLR for the two full-link cases: (a), (c), and (e) Case 1, and (b), (d), and (f) Case 2.}
\label{fig:fulllinkpatternsnew}
\end{figure}

Fig.~\ref{fig:fulllinkpatternsnew} extends the comparison to other observation directions. The models reproduce the overall EIRP patterns, while the EVM and ACLR patterns expose larger local differences. In particular, Poly-B shows substantial EVM deviations in some directions in Case 2, despite its relatively small target-direction error. PCN-C generally follows the circuit EVM and ACLR patterns closely.

PCN-C evaluates each full-link case in about one second, roughly four orders of magnitude faster than the circuit transient. The polynomial models are fastest. PCN-B takes longer because it requires many more feedback iterations, whereas PCN-C combines a short iteration sequence with the lowest waveform error.

\subsubsection{DC-Power Results}
\label{sec:dcvalidationnew}
The circuit reference gives average DC power from $P_{\mathrm{DC},i}^{\mathrm{circuit}}=V_{0i}\bar I_{0i}$. FCN-DC predicts it from input power, bias, and the effective reflection coefficient. Table~\ref{tab:dcvalidationnew} shows close agreement in both full-link cases, supporting the effective-reflection description for average DC power under the tested broadband loads.
\begin{table}[!t]
\caption{Effective-reflection DC-power accuracy across broadband full-link validation conditions}
\label{tab:dcvalidationnew}
\centering
\setlength{\tabcolsep}{11pt} 
\begin{tabular}{lcc}
\hline\hline
Model & Case 1 & Case 2\\ \hline
Circuit &$22.98$\,dBm& $20.63$\,dBm \\
FCN-DC &$22.95$\,dBm& $20.61$\,dBm\\\hline\hline
\end{tabular}
\end{table}

\subsubsection{Convergence Study}
\label{sec:convergencenew}
The five configurations are evaluated at the same 100 randomized array operating points within their working ranges. All use the same modulated waveform, antenna network, initialization $\boldsymbol a_2^{(0)}=\boldsymbol 0$, relaxation factor $\rho=0.4$, and iteration limit $K_{\max}=100$. Two threshold pairs are tested: $(\epsilon_{\mathrm{abs}},\epsilon_{\mathrm{rel}})=(0.01,0.01)$ and $(0.001,0.001)$ in Algorithm~\ref{alg:newforward}. Nonfinite waves or failure to meet these conditions within $K_{\max}$ count as failures. For the successful-run set $\mathcal C$, the convergence rate is $R_{\mathrm{conv}}=(|\mathcal C|/100)\,100\%$, and the mean iteration count is $\bar K_{\mathrm{conv}}=\sum_{q\in\mathcal C}K_q/|\mathcal C|$.
\begin{table}[!t]
\caption{Convergence over 100 randomized BFP650 PA--antenna operating points. Column pairs give $(\epsilon_{\mathrm{abs}},\epsilon_{\mathrm{rel}})$}
\label{tab:convergencenew}
\centering
\footnotesize
\setlength{\tabcolsep}{6pt}
\begin{tabular}{lcccc}
\hline\hline
 & \multicolumn{2}{c}{$(0.01,0.01)$}
 & \multicolumn{2}{c}{$(0.001,0.001)$} \\
\cline{2-3}\cline{4-5}
Model
 & \shortstack{Convergence\\Rate}
 & \shortstack{Mean\\Iterations}
 & \shortstack{Convergence\\Rate}
 & \shortstack{Mean\\Iterations} \\
\hline
Poly-F & $97\%$ & $11.20$& $96\%$ & $17.01$\\
Poly-B & $93\%$ & $12.57$ & $93\%$ & $18.48$\\
PCN-F  & $100\%$ & $9.78$& $100\%$ & $13.76$ \\
PCN-B  & $89\%$ & $26.45$ & $65\%$ & $42.28$ \\
PCN-C  & $100\%$ & $12.28$& $100\%$ & $17.03$ \\
\hline\hline
\end{tabular}
\end{table}

Table~\ref{tab:convergencenew} shows that PCN-F and PCN-C converge at every tested point for both tolerances, with PCN-F requiring fewer iterations. Tightening the tolerance substantially reduces PCN-B\textquotesingle s convergence rate and increases the iteration count of its successful runs. The polynomial models are less sensitive to this change, although neither converges at every operating point.

\begin{table*}[!t]
\caption{Beamforming constraints, port configurations, and target-direction comparison, including output-wave NMSE}
\label{tab:studysummarynew}
\centering
\footnotesize
\setlength{\tabcolsep}{3pt}
\renewcommand{\arraystretch}{1.12}
\begin{tabular*}{\textwidth}{@{\extracolsep{\fill}}lc*{12}{>{\centering\arraybackslash}c}@{}}
\hline\hline
\multicolumn{14}{l}{\textbf{Constraints:}\quad $P_{\mathrm r,0}=-34.1$ dBm,\quad $\mathrm{EVM}_{0,\mathrm{dB}}=-19.0$ dB,\quad $\mathrm{ACLR}_0=26$ dB.}\\
\multicolumn{14}{l}{$\alpha_{\min}=-15.0$ dBm,\quad $\alpha_{\max}=-5.0$ dBm,\quad $V_{\min}=2.5$ V,\quad $V_{\max}=3.5$ V,\quad $(\theta_0,\phi_0,r_0)=(25.0^\circ,0.0^\circ,10.0\,\mathrm m)$.}\\
\hline
\multicolumn{14}{c}{\textbf{Configurations}}\\
\hline
\multirow{2}{*}{Configuration} & \multirow{2}{*}{Band}
& \multicolumn{4}{c}{Bias} & \multicolumn{4}{c}{Drive power}
& \multicolumn{4}{c}{Phase delay}\\
\cline{3-6}\cline{7-10}\cline{11-14}
& & $V_{01}$ & $V_{02}$ & $V_{03}$ & $V_{04}$
& $P_{\mathrm{in},1}$ & $P_{\mathrm{in},2}$ & $P_{\mathrm{in},3}$ & $P_{\mathrm{in},4}$
& $\varphi_1$ & $\varphi_2$ & $\varphi_3$ & $\varphi_4$\\
\hline
Conventional & -- & $3.00$\,V & $3.00$\,V & $3.00$\,V & $3.00$\,V & $-10.8$\,dBm & $-10.8$\,dBm & $-10.8$\,dBm & $-10.8$\,dBm & $0.0^\circ$ & $76.1^\circ$ & $152.1^\circ$ & $228.2^\circ$\\
Common & -- & $2.85$\,V & $2.85$\,V & $2.85$\,V & $2.85$\,V & $-9.7$\,dBm & $-9.7$\,dBm & $-9.7$\,dBm & $-9.7$\,dBm & $0.0^\circ$ & $76.1^\circ$ & $152.1^\circ$ & $228.2^\circ$\\
Analog & -- & $2.80$\,V & $2.52$\,V & $2.54$\,V & $2.56$\,V & $-9.5$\,dBm & $-6.4$\,dBm & $-6.1$\,dBm & $-6.7$\,dBm & $0.0^\circ$ & $94.6^\circ$ & $149.6^\circ$ & $243.2^\circ$\\
\multirow{4}{*}{Digital} & 1 & \multirow{4}{*}{$2.78$\,V} & \multirow{4}{*}{$2.52$\,V} & \multirow{4}{*}{$2.54$\,V} & \multirow{4}{*}{$2.53$\,V} & $-8.7$\,dBm & $-6.5$\,dBm & $-6.0$\,dBm & $-6.7$\,dBm & $0.0^\circ$ & $86.6^\circ$ & $149.1^\circ$ & $242.7^\circ$\\
 & 2 &  &  &  &  & $-9.7$\,dBm & $-6.3$\,dBm & $-6.1$\,dBm & $-6.8$\,dBm & $0.0^\circ$ & $94.6^\circ$ & $150.3^\circ$ & $243.7^\circ$\\
 & 3 &  &  &  &  & $-7.0$\,dBm & $-6.4$\,dBm & $-6.2$\,dBm & $-8.6$\,dBm & $359.5^\circ$ & $95.6^\circ$ & $148.2^\circ$ & $243.4^\circ$\\
 & 4 &  &  &  &  & $-9.6$\,dBm & $-6.4$\,dBm & $-6.1$\,dBm & $-6.6$\,dBm & $352.0^\circ$ & $93.6^\circ$ & $148.8^\circ$ & $244.2^\circ$\\
No coupling & -- & $2.66$\,V & $2.61$\,V & $2.56$\,V & $2.55$\,V & $-9.5$\,dBm & $-6.8$\,dBm & $-6.6$\,dBm & $-6.6$\,dBm & $0.0^\circ$ & $88.6^\circ$ & $158.4^\circ$ & $233.7^\circ$\\
\hline
\end{tabular*}\par\nointerlineskip
\begingroup\setlength{\tabcolsep}{0pt}
\begin{tabular*}{\textwidth}{@{}>{\raggedright\arraybackslash}p{0.125\textwidth}*{7}{>{\centering\arraybackslash}p{0.125\textwidth}}@{}}
\multicolumn{8}{c}{\textbf{Model vs circuit simulation comparisons in the target direction}}\\
\hline
Configuration & Evaluation
& $b_2$ NMSE & $P_{\mathrm{t,tot}}$ & $P_{\mathrm{r,tot}}$
& EIRP & EVM & ACLR\\
\hline
\multirow{2}{*}{Conventional} & PCN-C / FCN-DC & $-32.4$\,dB & $24.0$\,dBm & $-34.1$\,dBm & $26.0$\,dBm & $-19.9$\,dB & $27.1$\,dB\\
 & Circuit & -- & $24.0$\,dBm & $-34.1$\,dBm & $26.0$\,dBm & $-19.8$\,dB & $26.9$\,dB\\
\multirow{2}{*}{Common} & PCN-C / FCN-DC & $-32.0$\,dB & $23.1$\,dBm & $-34.1$\,dBm & $26.0$\,dBm & $-19.0$\,dB & $26.1$\,dB\\
 & Circuit & -- & $23.2$\,dBm & $-34.1$\,dBm & $26.0$\,dBm & $-18.8$\,dB & $25.9$\,dB\\
\multirow{2}{*}{Analog} & PCN-C / FCN-DC & $-31.8$\,dB & $21.8$\,dBm & $-34.1$\,dBm & $26.0$\,dBm & $-19.5$\,dB & $26.3$\,dB\\
 & Circuit & -- & $21.8$\,dBm & $-34.0$\,dBm & $26.0$\,dBm & $-19.5$\,dB & $26.2$\,dB\\
\multirow{2}{*}{Digital} & PCN-C / FCN-DC & $-30.6$\,dB & $21.5$\,dBm & $-34.1$\,dBm & $26.0$\,dBm & $-19.5$\,dB & $26.2$\,dB\\
 & Circuit & -- & $21.5$\,dBm & $-34.1$\,dBm & $26.0$\,dBm & $-19.6$\,dB & $26.1$\,dB\\
\multirow{2}{*}{No coupling} & PCN-C / FCN-DC & $-30.3$\,dB & $21.7$\,dBm & $-34.1$\,dBm & $26.0$\,dBm & $-19.3$\,dB & $25.8$\,dB\\
 & Circuit & -- & $21.7$\,dBm & $-34.1$\,dBm & $26.0$\,dBm & $-19.5$\,dB & $25.8$\,dB\\
\hline\hline
\end{tabular*}\endgroup
\vspace{1mm}
\begin{minipage}{\textwidth}
\footnotesize
The $b_2$ NMSE compares PCN-C with the Circuit reference over all four ports and the complete 1600-sample record, without fitted gain, phase, or delay. For \emph{Digital}, the drive and phase columns contain $P_{\mathrm{drv},i}^{(b)}$ and $\varphi_i^{(b)}$ for band $b$. Each bias spans all four bands. PCN-C predicts the RF metrics, and FCN-DC provides the DC contribution to $P_{\mathrm{t,tot}}$. \emph{No coupling} refers to the design assumption. All final evaluations use full antenna coupling.
\end{minipage}
\end{table*}

\subsection{Discussion}
PA-level approximation accuracy does not establish accuracy or convergence by itself in the full link calculation. In the broadband PA-level tests, PCN-B is slightly more accurate than PCN-C, but its advantage is lost after the models are connected to the antenna network. The convergence differences reflect limited training coverage of the broadband-$\Gamma$ reflected-wave histories encountered during feedback iteration. Combined training provides a better balance: PCN-C maintains broadband waveform accuracy and converges at every tested randomized operating point for both tolerances. These results support assessing a PA model in the coupled array before using it for beamforming power optimization.

The required model fidelity depends on the evaluation objective. When only EIRP or radiated power is of interest, the constant-$\Gamma$ models Poly-F and PCN-F are practical choices in the tested cases because their power predictions agree well with the circuit reference and their evaluations are fast. Accurate radiated power, however, does not ensure an accurate radiated waveform or its EVM and ACLR. These communication metrics require a more accurate description of nonlinear distortion under broadband load feedback, for which PCN-C is the preferred choice. Its short evaluation time relative to the circuit transient makes repeated full-link calculations practical.

The DC results support a simpler model for average power consumption. FCN-DC follows the constant-load bias and input-power sweeps and predicts average DC power accurately under the tested broadband loads using an effective reflection coefficient. This coefficient need not reproduce the complete dynamic load for average-power prediction. Together with PCN-C using the reflected-wave history for waveform prediction, the two models provide the radiation, communication, and DC-power estimates needed for power optimization within the validated range.

\section{Power-Minimizing Beamforming of PA--Antenna Arrays}
\label{sec:applicationsnew}

The circuit-validated full-link framework is now used to minimize total electrical power under communication constraints. Load-pull-based PA behavioral models enable repeated performance evaluations without a circuit transient simulation for every optimization candidate. The example compares common operating-point control, analog and digital excitation, and a design obtained by neglecting mutual coupling. All configurations reuse the array, waveform, and receiver processing shown in Section~\ref{sec:fulllinkvalidationnew}, with the target direction specified in Table~\ref{tab:studysummarynew}.

\subsection{General Optimization Problem}
\label{sec:optimizationcommonnew}
The design variables are the excitation matrix $\boldsymbol A$ and bias vector $\boldsymbol V_0$ defined in Section~\ref{sec:PA-ANTnew}. The mean input power at port $i$ is $P_{\mathrm{in},i}=\bar a_{1i}^{\,2}/2$, where $\bar a_{1i}$ follows~\eqref{eq:newmeaninputwave}. Using the total electrical power in~\eqref{eq:newtotalpower}, the common optimization problem is
\begin{equation}
\label{eq:opt_problem1}
\begin{aligned}
\min_{\boldsymbol A,\boldsymbol V_0}\quad&
P_{\mathrm{t,tot}}(\boldsymbol A,\boldsymbol V_0)\\
\text{s.t.}\quad&
P_{\mathrm{r,tot}}(\theta_0,\phi_0,r_0)\geq P_{\mathrm r,0},\\
&\operatorname{EVM}(\theta_0,\phi_0,r_0)\leq\mathrm{EVM}_0,\\
&\operatorname{ACLR}(\theta_0,\phi_0,r_0)\geq\mathrm{ACLR}_0,\\
&\alpha_{\min}\leq P_{\mathrm{in},i}\leq\alpha_{\max},\\
&V_{\min}\leq V_{0i}\leq V_{\max},\quad i=1,\ldots,N,
\end{aligned}
\end{equation}
where $(\theta_0,\phi_0,r_0)$ is the target receiver location. $P_{\mathrm r,0}$, $\mathrm{EVM}_0$, and $\mathrm{ACLR}_0$ specify its communication requirements, while $\alpha_{\min},\alpha_{\max}$ and $V_{\min},V_{\max}$ bound the input powers and biases. All metrics depend on the excitations and biases through the forward solution. PCN-C predicts the port waves, and FCN-DC supplies the average DC-power contribution to $P_{\mathrm{t,tot}}$. Candidates whose forward solutions do not converge are rejected.

The configurations below restrict the structure of $\boldsymbol A$ and $\boldsymbol V_0$ within the same problem. Frequency-flat excitation follows~\eqref{eq:flatprecoderdefinitionnew}, with the phase delays $\varphi_i$ defined in~\eqref{eq:newanalogbeam}. \emph{Digital} excitation uses $A_{iu}=\sqrt{P_{\mathrm{drv},i}^{(b)}}e^{-j\varphi_i^{(b)}}$ for symbol entries $u$ whose subcarriers belong to sub-band $b=1,\ldots,4$, applying the same weight to its data and pilot entries. Here $P_{\mathrm{drv},i}^{(b)}$ is the reference-equivalent drive power specifying the weight magnitude, and $\varphi_i^{(b)}$ is its phase delay relative to the common transmitted symbol stream. The phase reference is $\varphi_1=0$ for frequency-flat excitation and $\varphi_1^{(1)}=0$ for \emph{Digital}. 

A genetic algorithm (GA) followed by constrained pattern search solves each bounded design problem. The optimization settings and candidate-selection procedure are given in Section S-IV of the supplementary material.

\subsection{Beamforming Example and Comparison}
\label{sec:beamformingexamplenew}
Table~\ref{tab:studysummarynew} combines the common requirements, port configurations, output-wave NMSE, and target-direction results. \emph{Conventional} fixes all PA biases at the nominal value of 3.00\,V, applies progressive phases toward the target direction, and determines a common port input power under these settings. \emph{Common} uses progressive phases and optimizes one shared input power and one shared bias. \emph{Analog} optimizes each port's frequency-flat amplitude, phase, and bias. \emph{Digital} divides the occupied band into four subbands and optimizes each port's amplitude and phase in each subband, with one bias per PA shared across all four. \emph{Common}, \emph{Analog}, and \emph{Digital} have 2, 11, and 35 independent real design variables, respectively. \emph{No coupling} uses the \emph{Analog} design variables but assumes no mutual coupling between antenna elements during optimization. All selected configurations are then evaluated with the complete coupled behavioral model and the circuit reference.

The circuit results show progressively lower total electrical power as control expands from \emph{Common} to \emph{Analog} and \emph{Digital}. Both \emph{Analog} and \emph{Digital} satisfy the received-power, EVM, and ACLR requirements. The four-subband \emph{Digital} design saves a further 0.3\,dB relative to \emph{Analog}, showing a modest additional benefit from frequency-selective excitation.

\emph{Common} retains uniform progressive phases, whereas \emph{Analog} and \emph{No coupling} select nonuniform phase increments. \emph{No coupling} retains the nonlinear PA response, self-reflections, and EEPs, and accounting for inter-port feedback further changes the selected phases. Progressive input phases therefore provide a useful steering baseline, but need not yield the most power-efficient operating point when nonlinear PA behavior and antenna loading are included in the joint amplitude, phase, and bias optimization.

\emph{No coupling} also selects a low-power configuration, but its ACLR falls below the requirement in both the fully coupled behavioral and circuit evaluations. Thus, when coupling is weak, neglecting it may still provide useful low-power settings, but cannot guarantee compliance with communication constraints. Similar received power and EIRP do not imply adequate spectral quality. Including mutual coupling in the optimization is preferable when these requirements must be met together.
\begin{figure}[!t]
\centering
\subfigure[]{\includegraphics[width=0.48\linewidth]{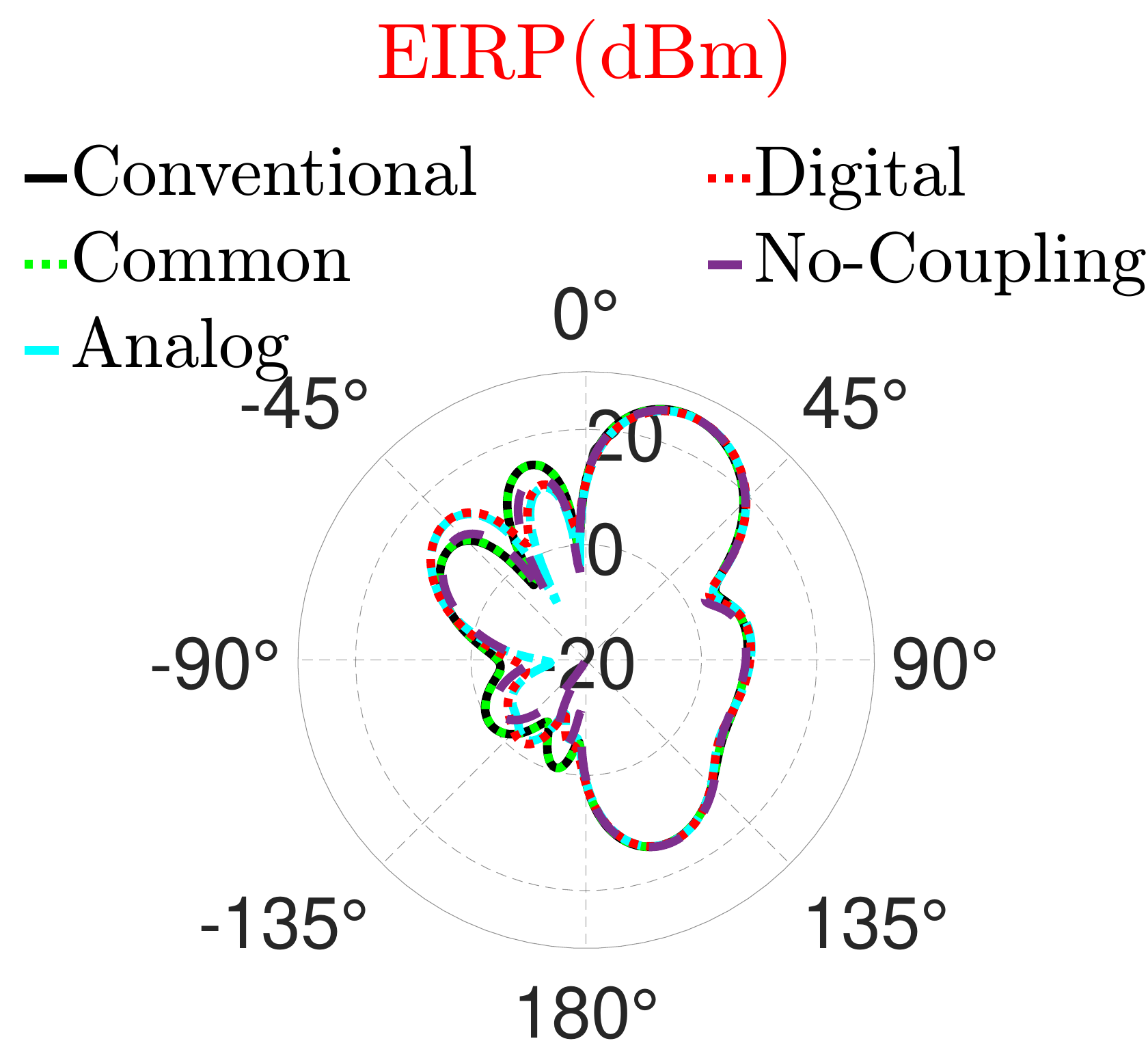}\label{fig:beamformingeirpnew}}
\hfill
\subfigure[]{\includegraphics[width=0.48\linewidth]{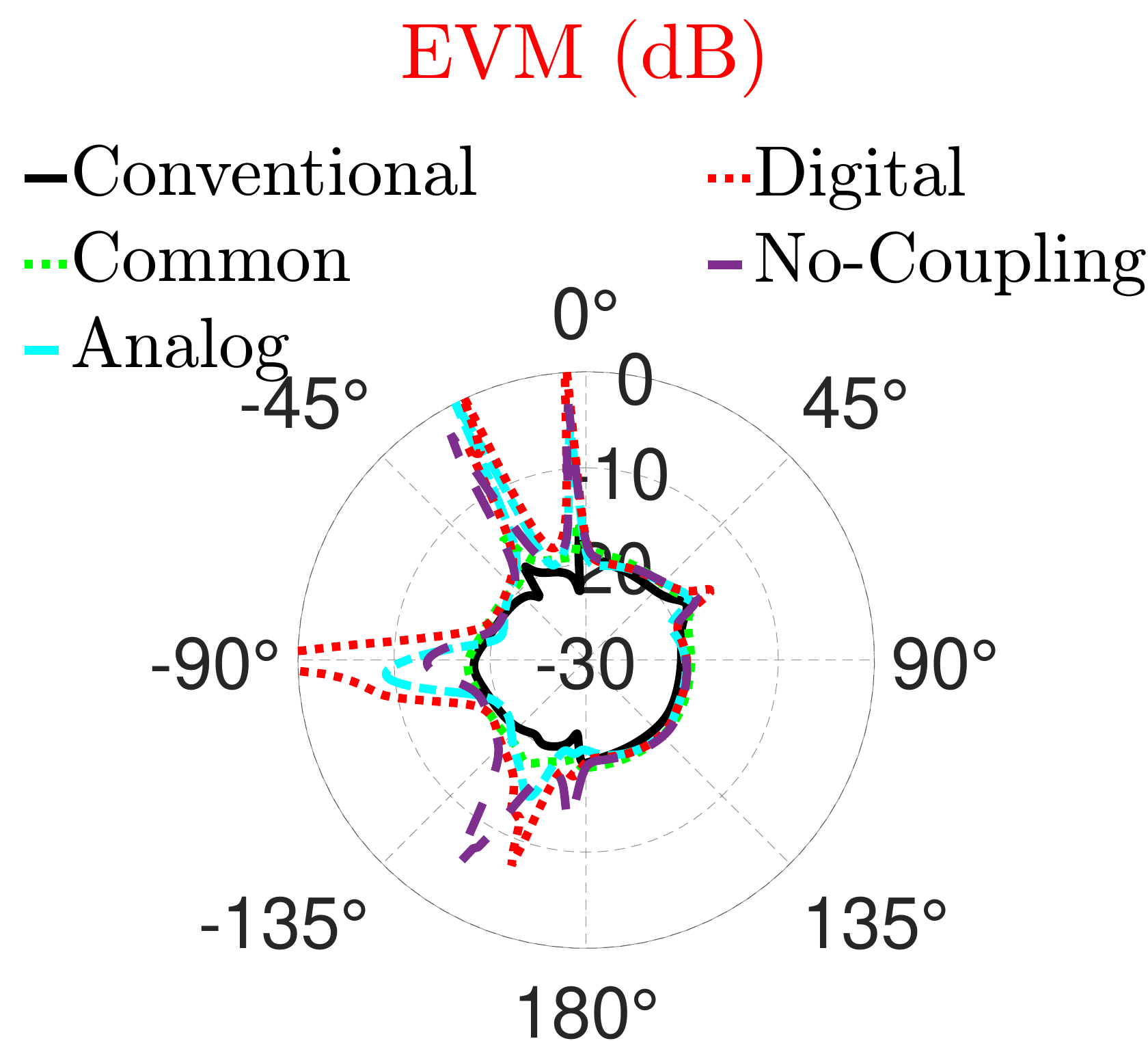}\label{fig:beamformingevmnew}}
\hfill
\subfigure[]{\includegraphics[width=0.48\linewidth]{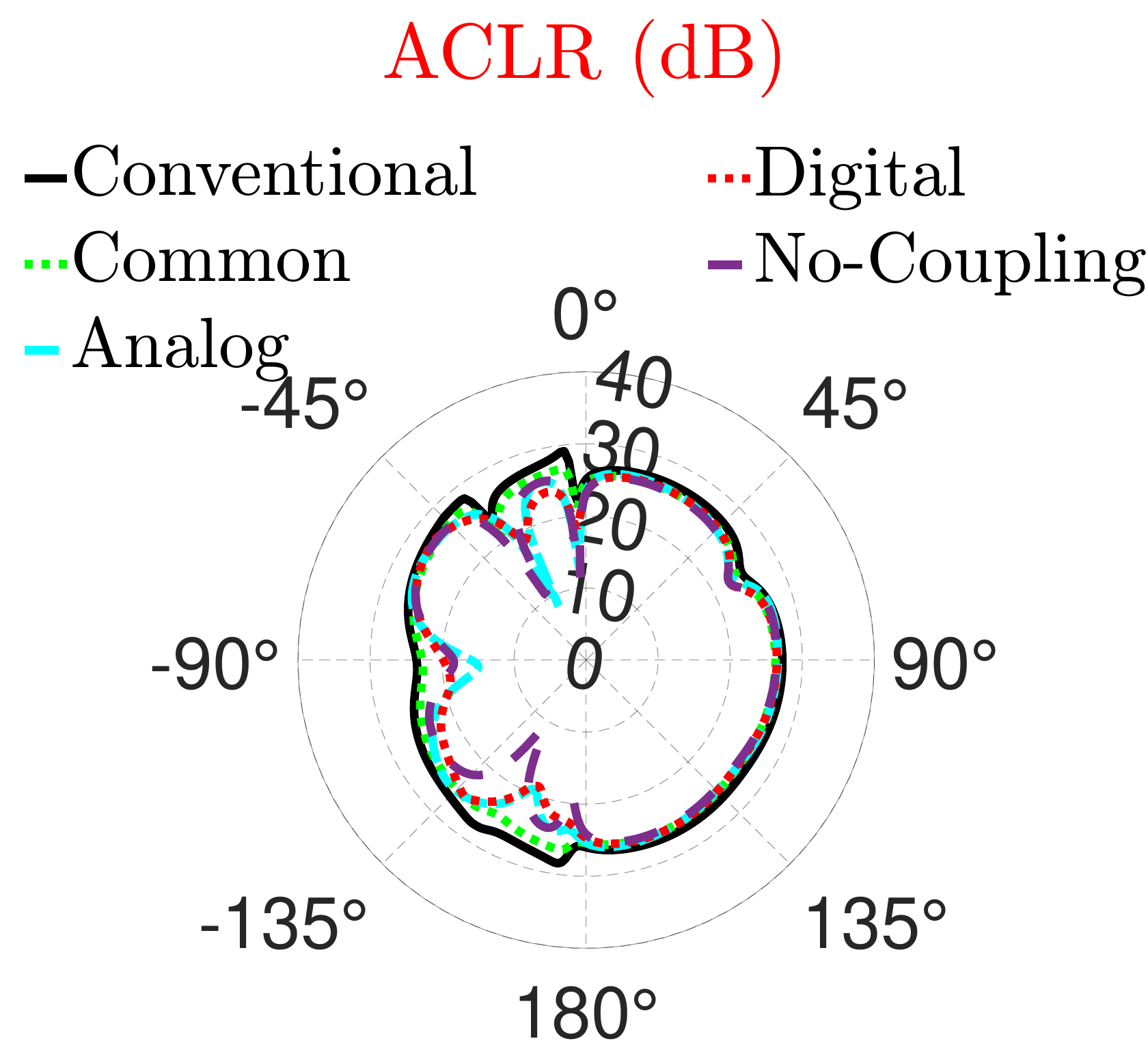}\label{fig:beamformingaclrnew}}
\caption{Beamforming comparison under target requirements: (a) directional EIRP, (b) EVM, and (c) ACLR at the fixed receiver distance $r_0$.}
\label{fig:beamformingcomparisonnew}
\end{figure}
Fig.~\ref{fig:beamformingcomparisonnew}(a) shows largely overlapping EIRP main lobes near the target direction, with more visible differences in sidelobes and nulls. The EVM and ACLR patterns in Fig.~\ref{fig:beamformingcomparisonnew}(b) and (c) show that similar main-lobe power does not imply similar communication quality in other directions. In particular, EVM varies markedly in some low-EIRP directions and high EVMs are mainly in pattern nulls. Since the constraints apply at the target receiver, lower total power need not be accompanied by improved EVM or ACLR at every other observation angle.

At the reported precision, the paired behavioral and circuit power and communication metrics agree within 0.2\,dB. This agreement supports using PCN-C and FCN-DC in place of repeated circuit transients during power optimization within the tested range. \emph{Common} has little constraint margin, and its circuit EVM and ACLR slightly violate the requirements. Constraint margins and circuit verification of the selected configuration therefore remain useful.

\section{Conclusion}
\label{sec:conclusionnew}
{This paper establishes a system-level time-domain model for design-stage analysis of coupled PA--antenna arrays under modulated excitation. The full-link framework predicts directional radiation, receiver-domain signal quality, and electrical power. PA behavioral models identified from circuit-based load-pull data accelerate these evaluations and are benchmarked against an independently solved transistor-level transient reference.} Within the tested range, combined training gives PCN-C a favorable balance of waveform accuracy and PA-antenna solver convergence, while FCN-DC accurately predicts average DC power under frequency-selective loading using an effective reflection coefficient. {For the study of power-efficient beamforming, controlling each PA's input power and bias together with the beamforming phases reduces electrical power consumption while meeting the received-power, EVM, and ACLR requirements. Even greater savings are possible with frequency-selective digital beamforming, which allows the excitation weights to vary across subbands. Neglecting mutual coupling between antenna elements during design can lead to configurations that meet the received-power target yet violate the ACLR requirement.}

\IEEEtriggeratref{9}
\IEEEtriggercmd{\balance}
\bibliographystyle{IEEEtran}
\footnotesize
\bibliography{sample.bib}

@book{molisch2010,
  title={Wireless Communications},
  author={Molisch, Andreas F.},
  edition={2},
  year={2011},
  publisher={Wiley-IEEE Press},
  isbn={9780470741870}
}

@ARTICLE{Fernandez2025Over,
  author={Fernandez, Joel and Anttila, Lauri and Buisman, Koen and Heino, Mikko and Fager, Christian and Eriksson, Thomas and Valkama, Mikko},
  journal={IEEE Trans. Circuits Syst. I, Reg. Papers}, 
  title={Over-the-Air Linearization of Phased Array Transmitters Affected by Load Modulation}, 
  year={2025},
  volume={72},
  number={5},
  pages={2366-2379},
  doi={10.1109/TCSI.2025.3527701}}

@book{root2013x,
  title={{X}-parameters: characterization, modeling, and design of nonlinear {RF} and microwave components},
  author={Root, David E and Verspecht, Jan and Horn, Jason and Marcu, Mihai},
  year={2013},
  publisher={Cambridge University Press},
  doi={10.1017/CBO9781139042970}
}

@inproceedings{siam2006adaptive,
  title={Adaptive multi-antenna power control in wireless networks},
  author={Siam, Mohammad Z and Krunz, Marwan and Muqattash, Alaa and Cui, Shuguang},
  booktitle={Proc. Int. Conf. Wireless Commun. Mobile Comput. (IWCMC)},
  pages={875--880},
  year={2006},
  doi={10.1145/1143549.1143724}
}

@ARTICLE{Iupikov2021A,
  author={Iupikov, Oleg A. and Perez-Cisneros, Jose-Ramon and Meyer, Petrie and Åkesson, Daniel and Maaskant, Rob and Buisman, Koen and Rehammar, Robert and Fager, Christian and Ivashina, Marianna V.},
  journal={IEEE Trans. Antennas Propag.}, 
  title={A Cavity-Backed Patch Antenna With Distributed Multi-Port Feeding, Enabling Efficient Integration With {Doherty} Power Amplifier and Band-Pass Filter}, 
  year={2021},
  volume={69},
  number={8},
  pages={4412-4422},
  doi={10.1109/TAP.2020.3048529}}

@ARTICLE{Kutinlahti2023Analyzing,
  author={Kutinlahti, Veli-Pekka and Lehtovuori, Anu and Viikari, Ville},
  journal={IEEE J. Microw.}, 
  title={Analyzing and Optimizing the {EIRP} of a Phase-Tunable Amplifier-Antenna Array}, 
  year={2023},
  volume={3},
  number={1},
  pages={52-59},
  doi={10.1109/JMW.2022.3207952}}

@ARTICLE{Hausmair2017Prediction,
  author={Hausmair, Katharina and Gustafsson, Sebastian and S{\'a}nchez-P{\'e}rez, C{\'e}sar and Landin, Per N. and Gustavsson, Ulf and Eriksson, Thomas and Fager, Christian},
  title={Prediction of Nonlinear Distortion in Wideband Active Antenna Arrays},
  journal={IEEE Trans. Microw. Theory Techn.},
  year={2017},
  volume={65},
  number={11},
  pages={4550--4563},
  doi={10.1109/TMTT.2017.2699962}
}

@INPROCEEDINGS{Cailleux2025Modelling,
  author={Cailleux, Aymeric and Hou, Jiayu and Ding, Yuan and Goussetis, George and Rochas, Pablo and Fraysse, Jean-Philippe},
  title={Modelling of Intermodulation Products From a Multiple Beams Transmitter Under Antennas Crosstalk},
  booktitle={Proc. IEEE Aerosp. Conf.},
  year={2025},
  doi={10.1109/AERO63441.2025.11068552}
}

@ARTICLE{Kutinlahti2023Over,
  author={Kutinlahti, Veli-Pekka and Lehtovuori, Anu and Viikari, Ville},
  journal={IEEE Access}, 
  title={Over-the-Air Suppression of Third-Order Intermodulation in a Two-Beam Steered Amplifier-Antenna Array}, 
  year={2023},
  volume={11},
  number={},
  pages={95225-95234},
  doi={10.1109/ACCESS.2023.3311487}}

@ARTICLE{Kalde2025Leveraging,
  author={Kalde, Jaanus and Kutinlahti, Veli-Pekka and Lehtovuori, Anu and Aabloo, Alvo and Viikari, Ville},
  journal={IEEE J. Microw.}, 
  title={Leveraging Mutual Coupling in Antenna-Amplifier Systems for Increased Reconfigurability}, 
  year={2025},
  volume={5},
  number={1},
  pages={59-67},
  doi={10.1109/JMW.2024.3499317}}

@INPROCEEDINGS{Kutinlahti2024Minimizing,
  author={Kutinlahti, Veli-Pekka and Lehtovuori, Anu and Viikari, Ville},
  booktitle={Proc. 54th Eur. Microw. Conf. (EuMC)}, 
  title={Minimizing Intermodulation Distortion in a Transmitting Antenna Array with Matching}, 
  year={2024},
  volume={},
  number={},
  pages={337-340},
  doi={10.23919/EuMC61614.2024.10732396}}

@ARTICLE{Kobal2022Digital,
  author={Kobal, Tugce and Zhu, Anding},
  journal={IEEE Trans. Microw. Theory Techn.}, 
  title={Digital Predistortion of {RF} Power Amplifiers With Decomposed Vector Rotation-Based Recurrent Neural Networks}, 
  year={2022},
  volume={70},
  number={11},
  pages={4900-4909},
  doi={10.1109/TMTT.2022.3209658}}

@ARTICLE{Kalde2025Widening,
  author={Kalde, Jaanus and Lehtovuori, Anu and Aabloo, Alvo and Viikari, Ville},
  journal={IEEE Access}, 
  title={Widening Frequency Envelope of an Antenna-Amplifier System With Coupling Structure}, 
  year={2025},
  volume={13},
  number={},
  pages={656-663},
  doi={10.1109/ACCESS.2024.3520225}}

@inproceedings{ghannouchi2011load,
  title={Load-pull techniques and their applications in power amplifiers design (Invited)},
  author={Ghannouchi, Fadhel M and Hashmi, MS},
  booktitle={Proc. IEEE Bipolar/BiCMOS Circuits Technol. Meeting (BCTM)},
  pages={133--137},
  year={2011},
  organization={IEEE},
  doi={10.1109/BCTM.2011.6082765}
}

@ARTICLE{Gibiino2018,
  author={Gibiino, Gian Piero and Łukasik, Konstanty and Barmuta, Paweł and Santarelli, Alberto and Schreurs, Dominique M. M.-P. and Filicori, Fabio},
  journal={IEEE Trans. Microw. Theory Techn.}, 
  title={A Two-Port Nonlinear Dynamic Behavioral Model of {RF PAs} Subject to Wideband Load Modulation}, 
  year={2018},
  volume={66},
  number={2},
  pages={831-844},
  doi={10.1109/TMTT.2017.2759115}}

@ARTICLE{Zargar2015A,
  author={Zargar, Hossein and Banai, Ali and Pedro, José C.},
  journal={IEEE Trans. Microw. Theory Techn.}, 
  title={A New Double Input-Double Output Complex Envelope Amplifier Behavioral Model Taking Into Account Source and Load Mismatch Effects}, 
  year={2015},
  volume={63},
  number={2},
  pages={766-774},
  doi={10.1109/TMTT.2014.2387842}}

@article{Jiang2022Block,
  author={Chengye Jiang and Hongmin Li and Wen Qiao and Guichen Yang and Qiao Liu and Guangjian Wang and Falin Liu},
  title={Block-Oriented Time-Delay Neural Network Behavioral Model for Digital Predistortion of {RF} Power Amplifiers},
  journal={IEEE Trans. Microw. Theory Techn.},
  volume={70},
  number={3},
  pages={1461--1473},
  year={2022},
  doi={10.1109/TMTT.2021.3124211}
}

@INPROCEEDINGS{Zhou2023MIMO,
  author={Zhou, Yiwei and Li, Weibo and Chen, Yongzhen},
  title={Nonlinear Modeling of {MIMO} Antenna Array Power Amplifiers Based on Time-Delay Neural Network},
  booktitle={Proc. IEEE 15th Int. Conf. ASIC (ASICON)},
  year={2023},
  pages={1--4},
  url={https://ieeexplore.ieee.org/document/10396440/}
}

@INPROCEEDINGS{Xue2026Power,
  author={Xue, Bing and Ala-Laurinaho, Juha and Viikari, Ville and Valkama, Mikko and Lehtovuori, Anu},
  title={Power Consumption Optimization of {Amplifier-Antenna} Array with {EIRP} Constraint},
  booktitle={Proc. 20th Eur. Conf. Antennas Propag. (EuCAP)},
  pages={1--5},
  year={2026},
  doi={10.23919/EuCAP68105.2026.11612383}
}

@article{Xu2026Directivity,
  author={Xu, Wei and Zhu, Lipeng and Ma, Wenyan and Liu, An and Zhang, Rui},
  title={Directivity Enhancement of Movable Antenna Arrays with Mutual Coupling},
  journal={IEEE Wireless Commun. Lett.},
  volume={15},
  pages={2759--2763},
  year={2026},
  doi={10.1109/LWC.2026.3684895}
}

@INPROCEEDINGS{Saabe2024RF,
  author={Saabe, Wissam and Mazière, Christophe and Delias, Arnaud and Mons, Sébastien and Ngoya, Edouard},
  booktitle={Proc. 103rd ARFTG Microw. Meas. Conf. (ARFTG)}, 
  title={{RF} Power Amplifier Model Extraction for Accurate and Fast Load Pull Simulations with Wideband Signals}, 
  year={2024},
  volume={},
  number={},
  pages={1-4},
  doi={10.1109/ARFTG61196.2024.10660675}}

@INPROCEEDINGS{Wang2026Neural,
  author={Wang, Yurui and Fernandez, Joel and Fischer-Bühner, Arne and Anttila, Lauri and Valkama, Mikko},
  booktitle={Proc. IEEE Topical Conf. RF/Microw. Power Amplifiers Radio Wireless Appl. (PAWR)}, 
  title={Neural Network Based Digital Predistortion for Digital {MIMO} Arrays Under Load Modulation}, 
  year={2026},
  volume={},
  number={},
  pages={65-68},
  doi={10.1109/PAWR69496.2026.11408472}}

@ARTICLE{Li2025Behavioral,
  author={Li, Ruiheng and Yao, Zhisheng and Wang, Yu and Lin, Yun and Ohtsuki, Tomoaki and Gui, Guan and Sari, Hikmet},
  journal={IEEE Trans. Veh. Technol.}, 
  title={Behavioral Modeling of Power Amplifiers Leveraging Multi-Channel Convolutional Long Short-Term Deep Neural Network}, 
  year={2025},
  volume={74},
  number={7},
  pages={11456-11460},
  doi={10.1109/TVT.2025.3543885}}

@INPROCEEDINGS{Ma2023TCN,
  author={Akram, Iqra and Ma, Yi and He, Ziming and Tong, Fei},
  booktitle={Proc. IEEE 98th Veh. Technol. Conf. (VTC2023-Fall)},
  title={Learning the Long-term Memory Effect of Power Amplifiers Using Temporal Convolutional Network},
  year={2023},
  pages={1--6},
  doi={10.1109/VTC2023-Fall60731.2023.10333622}}

@INPROCEEDINGS{Duan2025TCNDPD,
  author={Duan, Huanqiang and Versluis, Manno and Chen, Qinyu and de Vreede, Leo C. N. and Gao, Chang},
  booktitle={Proc. IEEE/MTT-S Int. Microw. Symp. (IMS)},
  title={{TCN-DPD}: Parameter-Efficient Temporal Convolutional Networks for Wideband Digital Predistortion},
  year={2025},
  pages={1103--1106},
  doi={10.1109/IMS40360.2025.11103923}}

@ARTICLE{Yang2025RVRTCNN,
  author={Yang, Jiayu and Zhao, Wending and Li, Yicheng and Wang, Wang and Li, Zixu and Li, Manni and Huang, Zijian and Lin, Yinyin and Yin, Yun and Xu, Hongtao},
  journal={IEEE Commun. Lett.},
  title={Digital Predistortion of Quadrature Digital Power Amplifiers Using {RVRTCNN}: Real-Valued Residual Temporal Convolutional Neural Network},
  year={2025},
  volume={29},
  number={9},
  pages={2028--2032},
  doi={10.1109/LCOMM.2025.3584212}}

@INPROCEEDINGS{Fernandez2025Neural,
  author={Fernandez, Joel and Anttila, Lauri and Buisman, Koen and Lampu, Vesa and Fager, Christian and Eriksson, Thomas and Valkama, Mikko},
  booktitle={Proc. IEEE/MTT-S Int. Microw. Symp. (IMS)}, 
  title={Neural Network based Nonlinear Forward Model Identification for Digital {MIMO} Arrays Under Load Modulation}, 
  year={2025},
  volume={},
  number={},
  pages={356-359},
  doi={10.1109/IMS40360.2025.11103765}}

@ARTICLE{Mengozzi2025Experimental,
  author={Mengozzi, M. and Saabe, W. and Angelotti, A. M. and El Fennouri, W. and Maziere, C. and Gasseling, T. and Gibiino, G. P.},
  title={Experimental Validation of a System-Level Model for Active Arrays Under Emulated Beam Steering},
  journal={IEEE Microw. Wireless Technol. Lett.},
  year={2025},
  volume={35},
  number={11},
  pages={1863--1866},
  doi={10.1109/LMWT.2025.3591250}}

@ARTICLE{Azad2022Bias,
  author={Azad, Ehsan M. and Bell, James J. and Quaglia, Roberto and Moreno Rubio, Jorge J. and Tasker, Paul J.},
  title={New Formulation of Cardiff Behavioral Model Including {DC} Bias Voltage Dependence},
  journal={IEEE Microw. Wireless Compon. Lett.},
  year={2022},
  volume={32},
  number={6},
  pages={607--610},
  doi={10.1109/LMWC.2022.3140653}}

@ARTICLE{Fernandez2026Scalable,
  author={Fernandez, Joel and Buisman, Koen and Anttila, Lauri and Fager, Christian and Eriksson, Thomas and Valkama, Mikko},
  title={Scalable Coupling Emulation for Active Antenna Arrays Under Load Modulation},
  journal={IEEE Microw. Wireless Technol. Lett.},
  year={2026},
  volume={36},
  number={7},
  pages={1216--1219},
  doi={10.1109/LMWT.2026.3668420}
}

@ARTICLE{Tang2024BiasCSWPL,
  author={Tang, Xiaoqiang and Raffo, Antonio and Donato, Nicola and Crupi, Giovanni and Cai, Jialin},
  title={Theoretical and Experimental Analysis of a {CSWPL} Behavioral Model for Microwave {GaN} Transistors Including {DC} Bias Voltages},
  journal={IEEE Trans. Comput.-Aided Design Integr. Circuits Syst.},
  year={2024},
  volume={43},
  number={3},
  pages={933--943},
  month=mar,
  doi={10.1109/TCAD.2023.3327095}
}

@ARTICLE{Cai2017LoadMismatch,
  author={Cai, Jialin and Gon{\c{c}}alves, Ricardo and Pedro, Jos{\'e} C.},
  title={A New Complex Envelope Behavioral Model for Load Mismatched Power Amplifiers},
  journal={Int. J. RF Microw. Comput.-Aided Eng.},
  year={2017},
  volume={27},
  number={6},
  pages={e21097},
  doi={10.1002/mmce.21097}
}

@ARTICLE{Barradas2017MIMOPower,
  author={Barradas, Filipe M. and Tom{\'e}, Pedro M. and Gomes, Jos{\'e} M. and Cunha, Telmo R. and Cabral, Pedro M. and Pedro, Jos{\'e} C.},
  title={Power, Linearity, and Efficiency Prediction for {MIMO} Arrays With Antenna Coupling},
  journal={IEEE Trans. Microw. Theory Techn.},
  year={2017},
  volume={65},
  number={12},
  pages={5284--5297},
  month=dec,
  doi={10.1109/TMTT.2017.2766067}
}

@ARTICLE{Dhar2018ReflectionAware,
  author={Dhar, Sagar K. and Abdelhafiz, Abubaker and Aziz, Mohsin and Helaoui, Mohamed and Ghannouchi, Fadhel M.},
  title={A Reflection-Aware Unified Modeling and Linearization Approach for Power Amplifier Under Mismatch and Mutual Coupling},
  journal={IEEE Trans. Microw. Theory Techn.},
  year={2018},
  volume={66},
  number={9},
  pages={4147--4157},
  month=sep,
  doi={10.1109/TMTT.2018.2859959}
}

@INPROCEEDINGS{Yu2020PolynomialAssisted,
  author={Yu, Yucheng and Yin, Hang and Yu, Chao and Cai, Jialin},
  title={Polynomial-Assisted Neural Network Behavioral Model of Wideband Radio Frequency Power Amplifiers for {5G} New Radio},
  booktitle={Proc. IEEE MTT-S Int. Conf. Numer. Electromagn. Multiphys. Model. Optim. (NEMO)},
  year={2020},
  pages={1--4},
  month=dec,
  doi={10.1109/NEMO49486.2020.9343625}
}

@ARTICLE{Silva2026BoxOriented,
  author={Silva, Lesthuruge and Bulusu, S. S. Krishna Chaitanya and Rajatheva, Nandana and Leinonen, Marko E. and Tervo, Nuutti},
  title={Neural Network-Based Box-Oriented Framework for Behavioral Modeling and Digital Predistortion of Power Amplifiers},
  journal={IEEE Trans. Mach. Learn. Commun. Netw.},
  year={2026},
  volume={4},
  pages={662--676},
  doi={10.1109/TMLCN.2026.3678149}
}

@ARTICLE{Welch1967Spectrum,
  author={Welch, Peter D.},
  title={The Use of Fast {Fourier} Transform for the Estimation of Power Spectra: A Method Based on Time Averaging over Short, Modified Periodograms},
  journal={IEEE Trans. Audio Electroacoust.},
  year={1967},
  volume={15},
  number={2},
  pages={70--73},
  month=jun,
  doi={10.1109/TAU.1967.1161901}
}

@INPROCEEDINGS{Kingma2015Adam,
  author={Kingma, Diederik P. and Ba, Jimmy},
  title={{Adam}: A Method for Stochastic Optimization},
  booktitle={Proc. Int. Conf. Learn. Represent. (ICLR)},
  year={2015},
  address={San Diego, CA, USA},
  month=may,
  url={https://arxiv.org/abs/1412.6980}
}

@ARTICLE{Raich2004Orthogonal,
  author={Raich, Raviv and Qian, Hua and Zhou, G. Tong},
  title={Orthogonal Polynomials for Power Amplifier Modeling and Predistorter Design},
  journal={IEEE Trans. Veh. Technol.},
  year={2004},
  volume={53},
  number={5},
  pages={1468--1479},
  month=sep,
  doi={10.1109/TVT.2004.832415}
}

@ARTICLE{Karniadakis2021PhysicsInformed,
  author={Karniadakis, George Em and Kevrekidis, Ioannis G. and Lu, Lu and Perdikaris, Paris and Wang, Sifan and Yang, Liu},
  title={Physics-Informed Machine Learning},
  journal={Nat. Rev. Phys.},
  year={2021},
  volume={3},
  number={6},
  pages={422--440},
  month=jun,
  doi={10.1038/s42254-021-00314-5}
}

@book{balanis2016antenna,
  author={Balanis, Constantine A.},
  title={Antenna Theory: Analysis and Design},
  edition={4},
  publisher={Wiley},
  year={2016},
  isbn={9781118642061},
  url={https://www.wiley.com/en-us/shop/general-introductory-electrical-electronics-engineering/antenna-theory-analysis-and-design-4th-edition-p-9781118642061}
}

@article{Chou2022Radiation,
  author={Chou, Hsi-Tseng and Wu, Rui-Zhe and Akinsolu, Mobayode O. and Liu, Yushi and Liu, Bo},
  title={Radiation Optimization for Phased Arrays of Antennas Incorporating the Constraints of Active Reflection Coefficients},
  journal={IEEE Trans. Antennas Propag.},
  year={2022},
  volume={70},
  number={12},
  pages={11707--11717},
  doi={10.1109/TAP.2022.3209660}
}

@article{Cavillot2023Embedded,
  author={Cavillot, Jean and Tihon, Denis and {Bui Van}, Ha and Craeye, Christophe},
  title={Embedded Patterns and Extended Array Admittance Matrix},
  journal={IEEE Antennas Wireless Propag. Lett.},
  year={2023},
  volume={22},
  number={11},
  pages={2665--2669},
  doi={10.1109/LAWP.2023.3285310}
}

@article{Emadeddin2023WideScan,
  author={Emadeddin, Ahmad and Jonsson, B. L. G.},
  title={Wide Scan, Active {K}-Band, Direct-Integrated Phased Array for Efficient High-Power {Tx}-Generation},
  journal={IEEE Trans. Antennas Propag.},
  year={2023},
  volume={71},
  number={9},
  pages={7579--7584},
  doi={10.1109/TAP.2023.3281075}
}

@article{Vilenskiy2021CoDesign,
  author={Vilenskiy, Artem R. and Liao, Wan-Chun and Maaskant, Rob and Vassilev, Vessen and Iupikov, Oleg A. and Emanuelsson, Thomas and Ivashina, Marianna V.},
  title={Co-Design and Validation Approach for Beam-Steerable Phased Arrays of Active Antenna Elements With Integrated Power Amplifiers},
  journal={IEEE Trans. Antennas Propag.},
  year={2021},
  volume={69},
  number={11},
  pages={7497--7507},
  doi={10.1109/TAP.2021.3076255}
}

@article{Sun2026Transmitting,
  author={Sun, Liying and Lu, Yunlong and You, Yang and Yan, Ningning and Wang, Yi},
  title={Transmitting Circular-Polarized Phased Array With Self-Packaged, Direct Integrated Active Elements},
  journal={IEEE Trans. Antennas Propag.},
  year={2026},
  volume={74},
  number={9},
  pages={9090--9095},
  doi={10.1109/TAP.2026.3712388}
}

@article{Pozar1994ActivePattern,
  author={Pozar, David M.},
  title={The Active Element Pattern},
  journal={IEEE Trans. Antennas Propag.},
  year={1994},
  volume={42},
  number={8},
  pages={1176--1178},
  doi={10.1109/8.310010}
}

@article{Bagheri2023Gapwaveguide,
  author={Bagheri, Alireza and Bencivenni, Carlo and Gustafsson, Magnus and {Alay{\'o}n Glazunov}, Andr{\'e}s},
  title={A 28 {GHz} {$8 \times 8$} Gapwaveguide Phased Array Employing {GaN} Front-End With 60 {dBm EIRP}},
  journal={IEEE Trans. Antennas Propag.},
  year={2023},
  volume={71},
  number={5},
  pages={4510--4515},
  doi={10.1109/TAP.2023.3240837}
}

@article{Zhao2025Heatsink,
  author={Zhao, Binshan and Tang, Min and Lan, Shunxiang and Xu, Qihao and Zhang, Yue-Ping and Mao, Junfa},
  title={Wideband Circularly Polarized Active Heatsink Antenna Array},
  journal={IEEE Trans. Antennas Propag.},
  year={2025},
  volume={73},
  number={6},
  pages={3767--3776},
  doi={10.1109/TAP.2025.3543085}
}
\end{document}